\documentclass[11pt,a4paper]{article}
\usepackage[T1]{fontenc}
\usepackage[utf8]{inputenc}
\usepackage{lmodern}
\usepackage[margin=2.4cm]{geometry}
\usepackage{amsmath,amssymb}
\usepackage{graphicx}
\usepackage{booktabs}
\usepackage{array}
\usepackage{multirow}
\usepackage[font=small,labelfont=bf]{caption}
\usepackage[numbers,sort&compress]{natbib}
\usepackage{xcolor}
\usepackage{microtype}
\usepackage[colorlinks=true,linkcolor=black,citecolor=black,urlcolor=black]{hyperref}

\newcommand{\iso}[2]{\ensuremath{{}^{#1}\mathrm{#2}}}
\newcommand{\Bz}{B_0}
\newcommand{\Bperp}{B_\perp}
\newcommand{\Thalf}{T_{1/2}}
\newcommand{\Nmin}{N_\mathrm{min}}
\newcommand{\Tsys}{T_\mathrm{sys}}

\graphicspath{{figs/}}

\title{On-chip electron paramagnetic resonance with radioactive ion beams at ISOLDE}
\author{Lino~M.~C.~Pereira\thanks{lino.pereira@kuleuven.be}\\[4pt]
\small KU Leuven, Quantum Solid-State Physics, Celestijnenlaan 200D, 3001 Leuven, Belgium}
\date{}

\hypersetup{pdfauthor={Lino M. C. Pereira},pdftitle={On-chip electron paramagnetic resonance with radioactive ion beams at ISOLDE}}
\begin{document}
\maketitle

\begin{abstract}
\noindent The radioactive decay of an implanted isotope can be used to assign a spectroscopic signal to a chemical element, as recently shown at ISOLDE for photoluminescence. Here, we propose to extend this approach to electron paramagnetic resonance (EPR), in order to associate a spin state with an element even when no optical transition is known, with the hyperfine structure of the implanted nucleus as a second label. Since an implanted layer contains too few spins for conventional cavity EPR, we consider on-chip EPR, with the layer in the near field of a planar microwave resonator. We discuss three cases: the neutral tin- and lead-vacancy centers in diamond, whose EPR spectra have not been assigned; defects coupled to ground-state \iso{229}{Th} nuclei in fluorides, for nuclear clocks; and Pa- and Ac-related centers in diamond, for studies of fundamental symmetries. Our estimates indicate that, under favorable conditions, a known EPR transition could be detected even if only a small fraction of the implanted atoms form the center. The measured spin Hamiltonians would guide the search for the optical transitions of these centers and the optical detection of their spin resonance.
\end{abstract}

\section{Introduction}

Radioactive isotopes have been used at ISOLDE for several decades to study defects and impurities in solids \cite{Catherall2017,Johnston2017}. Emission channeling (EC) determines the lattice sites occupied by the implanted atoms \cite{Hofsaess1991,Wahl2020}, and perturbed angular correlation and M\"ossbauer spectroscopy probe the local fields at the nucleus. In radiotracer deep level transient spectroscopy \cite{Petersen1990} and radiotracer photoluminescence (PL) \cite{Magerle1995,Biesmans2026}, the change in the intensity of a signal as one element decays into another allows an electrical level or an optical transition to be assigned to a particular element.
For many paramagnetic defects, however, it is unclear whether they are optically active and, if so, at which wavelengths. Electron paramagnetic resonance (EPR) probes the magnetic dipole transitions between the spin levels of a defect and gives its spin, $g$ tensor, zero-field splitting and hyperfine couplings, even before an emission band or a spin-dependent optical cycle has been identified. In diamond, for example, the spin $S=1$ and the \iso{29}{Si} hyperfine structure of the KUL1 center led to its identification as the neutral silicon-vacancy center (SiV$^0$) \cite{Edmonds2008}, whereas its optical transition was assigned subsequently \cite{DHaenens2011} and its spin resonance was later detected optically via bound-exciton states \cite{Zhang2020}.

With a radioactive isotope, the element can be identified by EPR as in radiotracer PL, i.e. from the evolution of the spectrum during the decay: in neutron-irradiated bulk ZnO, the \iso{65}{Cu}$^{2+}$ hyperfine pattern appears as \iso{65}{Zn} (244~d) decays \cite{Recker2014}. For ion-implanted samples, however, the main difficulty is the small number of spins contributing to any one line. Lattice damage typically limits the fluence to $10^{12}$--$10^{13}$ atoms per cm$^2$, so that for a beam spot of a few mm$^2$ about $10^{11}$ atoms are distributed within a few tens of nm of the surface. Only a fraction of these atoms form the defect of interest in its paramagnetic charge state, and the signal is further divided among defect orientations and hyperfine components. In addition, the microwave mode of a conventional EPR cavity occupies a volume of the order of cm$^3$, of which the implanted layer accounts for only a minute fraction (i.e. the filling factor is very small).
A planar microresonator concentrates the microwave magnetic field within tens of \textmu m of the patterned conductor, i.e. in a much smaller volume, so that an implanted layer placed at this distance occupies a much larger fraction of the mode. Two room-temperature microresonator designs have reached $2.3\times10^{9}$ and $6\times10^{5}$~spins/(G\,$\sqrt{\mathrm{Hz}}$) \cite{Narkowicz2005,Abhyankar2020} and, in echo measurements at cryogenic temperatures, superconducting resonators read out with quantum-limited amplifiers have reached 65 and 12~spins/$\sqrt{\mathrm{Hz}}$ \cite{Probst2017,Ranjan2020} (see also Ref.~\cite{Bienfait2016}). Since the sensitivity depends strongly on the linewidth, the sample geometry and the detection scheme, these values cannot be transferred directly to an implanted layer. We therefore estimate the sensitivity for specific resonator designs (Sec.~\ref{sec:readers}).

Here, we propose an on-chip EPR experiment that combines planar resonators with radioactive ion beams at ISOLDE, to be implemented by the Quantum Materials and Technologies (QMT) collaboration. We refer to the planar resonator used to detect the EPR signal as the reader. We consider three cases from our ongoing research in which no optical transition has been assigned to the center of interest. The first is the identification of the neutral tin- and lead-vacancy centers in diamond, for which no experimental EPR spectrum has been assigned, using the decay and the nuclear spin of \iso{121}{Sn} and \iso{209}{Pb} (Sec.~\ref{sec:radiotracer}). The second is the identification of paramagnetic defects in fluorides that are coupled to a thorium nucleus in its ground state, and the measurement of the strength of this coupling (Sec.~\ref{sec:th}). The third concerns the vacancy complexes of Pa and Ac in diamond, which have been proposed for searches for symmetry-violating nuclear moments \cite{Singh2019,Morris2024}: we discuss how to establish whether these complexes form upon implantation and how to determine their spin Hamiltonians by EPR (Sec.~\ref{sec:pa}). The EPR signal depends on how many spins contribute to a given line, the population difference between the two levels and the transition matrix element. For each experiment we calculate the microwave field at the implanted layer and estimate the linewidths, relaxation times and receiver noise from published measurements on related systems, where available. In a first search, the uncertainty in the spin Hamiltonian determines the range of fields we have to cover. For a transition at a known resonance field, we calculate the yield required for detection in a one-hour scan (Sec.~\ref{sec:readers}), i.e. the fraction of the atoms implanted at $10^{13}$~cm$^{-2}$ that must form the paramagnetic center.

\section{Radiotracer EPR in diamond}
\label{sec:radiotracer}

\subsection{Decay and hyperfine structure}

\begin{figure}[t]
\centering
\includegraphics[width=\textwidth]{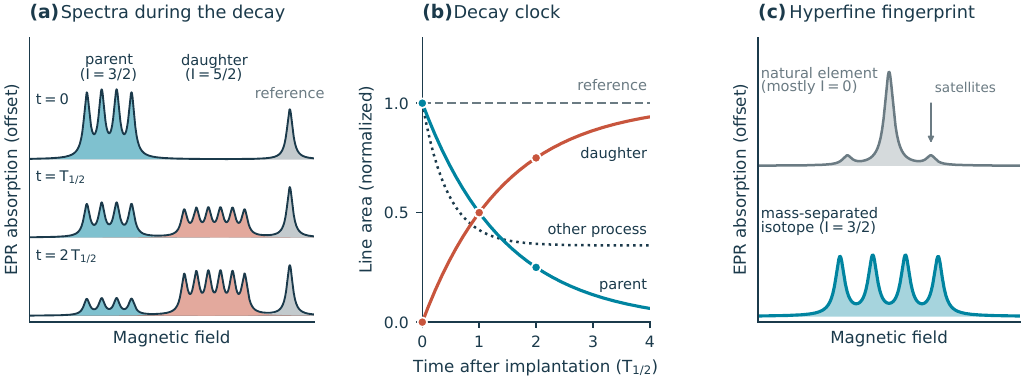}
\caption{Principle of radiotracer EPR (schematic spectra). (a) Spectra recorded at three times after the implantation of a radioactive isotope with a stable daughter, assuming no daughter atoms initially and fixed yields: the lines of a center containing the parent isotope decrease, those of a center containing the daughter isotope increase and a reference line that does not involve the implanted atom remains constant. (b) Corresponding line areas as a function of time, in units of the half-life $\Thalf$, compared to a process of different origin and time constant (dotted line); the areas are normalized separately. (c) Hyperfine fingerprint: for the natural element, only the minority of centers with a nonzero nuclear spin $I$ produces satellites of the main line, whereas for a mass-separated isotope (here $I=3/2$) every center contributes to a pattern of $2I+1$ lines. The vertical scales in (c) are arbitrary.}
\label{fig:labels}
\end{figure}

For an implanted radioactive isotope with nonzero nuclear spin, the time dependence of the line intensity and the hyperfine structure provide two labels in the EPR spectrum (Fig.~\ref{fig:labels}). At a given mass setting of the separator, the measured beam composition and implantation history determine how the populations of the parent and daughter isotopes evolve with time. At fixed temperature, charge state and microwave response, the integrated absorption of a center containing the parent isotope decreases with the nuclear half-life $\Thalf$ once feeding by radioactive precursors has ceased, whereas lines associated with the daughter can grow in as the parent decays [Fig.~\ref{fig:labels}(a) and \ref{fig:labels}(b)]. We have demonstrated this first label at ISOLDE by radiotracer PL \cite{Biesmans2026}: \iso{75}{Ga} ($\Thalf=126$~s) was implanted in diamond (30~keV, $3\times10^{11}$~cm$^{-2}$ over a spot of 2~mm diameter) and decayed to \iso{75}{Ge}. After annealing at 900~$^\circ$C for 10~min, the PL band of the negatively charged germanium-vacancy center (GeV$^-$, zero-phonon line at 602.8~nm) decayed with a half-life of $82.3^{+2.5}_{-2.3}$~min, in agreement with the 82.78(4)~min half-life of \iso{75}{Ge}. Following the integrated intensity of an EPR line in the same way would extend this method to paramagnetic configurations of the parent and daughter elements for which no optical transition is known.
Lines of intrinsic defects created during implantation have no direct dependence on the nuclear decay, although, even at room temperature, charge-state recovery and defect annealing can change the area of a line [dotted line in Fig.~\ref{fig:labels}(b)]. We would therefore record a reference spectrum after the decay and, where the lines are resolved, fit the parent, daughter and background contributions separately. Repeating the measurement with a second isotope of the same element, where available, would allow us to test the assignment using the difference in half-lives.

The hyperfine interaction with the implanted nucleus provides the second label. At natural abundance, only a minority of the group-IV atoms have nonzero nuclear spin $I$ (4.7\% for \iso{29}{Si}, 7.8\% for \iso{73}{Ge}, 16.6\% for the $I=1/2$ isotopes of Sn and 22.1\% for \iso{207}{Pb} in a typical Pb sample), so that the corresponding hyperfine lines generally appear as weak satellites. If we implant a selected isotope with nonzero spin, every center containing it contributes to the hyperfine pattern. In the high-field limit, one coupled nucleus gives $2I+1$ components per electronic transition [Fig.~\ref{fig:labels}(c)]. For isotopes of the same element in the same center, the magnetic hyperfine tensor scales approximately with $\mu/I$, where $\mu$ is the nuclear magnetic moment. The number of components thus gives the nuclear spin and the splitting constrains the unpaired spin density at the impurity site. A different hyperfine pattern can appear as the daughter grows in. Unlike the decay, this label is available in a single spectrum and for long-lived isotopes, provided that the hyperfine structure is resolved.

\subsection{Neutral group-IV vacancy centers}

The split-vacancy centers XV in diamond (X = Si, Ge, Sn or Pb), with the impurity midway between two vacant lattice sites in $D_{3d}$ symmetry, are among the most studied solid-state single-photon emitters \cite{Bradac2019,Thiering2018}. In the negative charge state (XV$^-$, $S=1/2$), phonon-mediated transitions between the orbital branches of the ground state limit the spin coherence, to an extent that varies strongly along the series \cite{Thiering2018,Goerlitz2022}. For SnV$^-$, the large spin-orbit coupling suppresses the magnetic dipole transition of the spin qubit. Microwave control has, however, been demonstrated on a strained center \cite{Rosenthal2023}. The neutral charge state (XV$^0$) is predicted to have an orbital-singlet $S=1$ ground state \cite{Thiering2019,Ciccarino2020}, i.e. without the orbital branches that limit the coherence of XV$^-$. Accordingly, SiV$^0$ can combine, at low temperature, a spin-lattice relaxation time $T_1$ of about 45~s with a Hahn-echo $T_2$ of about 1~ms \cite{Rose2018Science,Rose2018PRB}.

In Ge-doped diamond grown at high pressure and high temperature, a center with $S=1$, $D_{3d}$ symmetry, a zero-field splitting $D=80.3$~mT (about 2.25~GHz) and \iso{73}{Ge} hyperfine structure was observed by EPR and assigned to GeV$^0$ \cite{Nadolinny2016pssa,Nadolinny2017}. Isotope measurements link a 1.979~eV zero-phonon line to Ge, but its assignment to GeV$^0$ \cite{Krivobok2020} remains tentative. For SnV$^0$ and PbV$^0$, the electronic structure has been calculated \cite{Thiering2019,Ciccarino2020,Gali2023}, but, to our knowledge, neither an EPR spectrum nor an optical transition has been assigned: a search for SnV$^0$ emission between 620 and 900~nm in samples containing SnV$^-$ found no identifiable SnV$^0$ line \cite{Goerlitz2022}, and the origin of a 715~nm feature in Pb-implanted diamond has not been established \cite{Chen2025}. Since the EPR measurements considered here require a paramagnetic ground state but not a known optical transition, we consider an EPR search for \iso{121}{SnV}$^0$ at 4.5~K and, for comparison, for \iso{209}{PbV}$^0$, which requires a higher field (Sec.~\ref{sec:fewGHz}). For SnV$^0$ we could also use bulk Sn-doped diamond \cite{Palyanov2019Sn} or diamond implanted with \iso{117}{Sn} or \iso{119}{Sn}.
For \iso{121}{Sn} ($\Thalf=27.0$~h, $I=3/2$) and \iso{209}{Pb} (3.235~h, $I=9/2$) we could use both the decay of the line and its hyperfine structure to test the assignment. Both isotopes decay by $\beta^-$ emission \cite{Nubase26} to group-V elements (Table~\ref{tab:isotopes}). A beam of mass 121 may also contain the long-lived isomer \iso{121m}{Sn}, whose contribution would be accounted for separately.

For \iso{121}{Sn}, EC places about 40\% of the implanted atoms near the bond center characteristic of the split-vacancy configuration just after implantation ($2\times10^{12}$~cm$^{-2}$, 60~keV) and about 30\% at the ideal bond center after annealing at 920~$^\circ$C \cite{Wahl2020}. EC also gives the structural yield of GeV centers \cite{Wahl2024Ge}. Preliminary EC data place some \iso{209}{Pb} at bond centers directly after room-temperature implantation \cite{Wahl2024Pb}.
The fraction of the SnV and PbV centers in the neutral charge state, however, remains to be measured. The results for SiV$^0$ indicate how we could vary this fraction by controlling the Fermi level. In specially prepared diamond, boron doping converted more than 80\% of the Si to SiV$^0$ \cite{Rose2018Science}, and a surface treatment stabilized the neutral charge state of shallow centers in undoped diamond \cite{Zhang2023}.

The relaxation times $T_1$ and $T_2$, which determine the detection scheme (Sec.~\ref{sec:sens}), are not known for SnV$^0$ and PbV$^0$. For SiV$^0$, the onset of thermally activated relaxation depends strongly on the field orientation \cite{Rose2018PRB} and, for GeV$^0$, an activation energy of 39(6)~meV was reported between 80 and 110~K \cite{Komarovskikh2018}. The estimates of Sec.~\ref{sec:examples} are therefore given for two sets of linewidths and relaxation times at 4.5~K, and for a separate room-temperature scenario for Sn. At 4.5~K, both sets assume a much smaller product $T_1T_2$ than for SiV$^0$, as might result from faster spin relaxation due to stronger spin-orbit coupling.

\begin{table}[t]
\centering
\caption{Isotopes considered in this work: half-life $\Thalf$, nuclear spin and parity $I^\pi$ of the ground state (tentative assignments in parentheses) and main decay mode and, where relevant, daughter isotope ($\varepsilon$: electron capture) \cite{Nubase26,NuDat} (\iso{229}{Pa}: Ref.~\cite{Kondev2026}). The last column gives the role of the isotope in the proposed experiments.}
\label{tab:isotopes}
\small
\begin{tabular}{@{}llllp{6.6cm}@{}}
\toprule
Isotope & $\Thalf$ & $I^\pi$ & Decay & Role \\
\midrule
\iso{121}{Sn} & 27.0 h & $3/2^+$ & $\beta^-$ (\iso{121}{Sb}) & Radiotracer for SnV$^0$; lattice location known \cite{Wahl2020} \\
\iso{209}{Pb} & 3.235 h & $9/2^+$ & $\beta^-$ (\iso{209}{Bi}) & Radiotracer for PbV$^0$, higher-field comparison \\
\iso{75}{Ge} & 82.8 min & $1/2^-$ & $\beta^-$ (\iso{75}{As}) & Decay label demonstrated by radiotracer PL \cite{Biesmans2026} \\
\midrule
\iso{229}{Th} & $7.9\times10^{3}$ y & $5/2^+$ & $\alpha$ & Ground-state hyperfine pattern of Th-related centers \\
\iso{230}{Th} & $7.6\times10^{4}$ y & $0^+$ & $\alpha$ & Spin-zero reference after precursor implantation \\
\iso{231}{Th} & 25.5 h & $5/2^+$ & $\beta^-$ (\iso{231}{Pa}) & Elemental test by decay and ingrowth \\
\iso{232}{Th} & $1.4\times10^{10}$ y & $0^+$ & $\alpha$ & Spin-zero reference using natural thorium \\
\midrule
\iso{231}{Pa} & $3.26\times10^{4}$ y & $3/2^-$ & $\alpha$ & Long-lived isotope for first studies of Pa-related centers in diamond \\
\iso{229}{Pa} & 1.54 d & $5/2^+$ & $\varepsilon$ & Candidate for symmetry tests \cite{Singh2019} \\
\iso{225}{Ac} & 9.92 d & $(3/2^-)$ & $\alpha$ & Ac-related centers in diamond \\
\iso{227}{Ac} & 21.8 y & $3/2^-$ & $\beta^-$ & Ac-related centers in diamond \\
\bottomrule
\end{tabular}
\end{table}

\subsection{\texorpdfstring{Spin transitions of SnV$^0$ and PbV$^0$ in a transverse field}{Spin transitions of SnV0 and PbV0 in a transverse field}}
\label{sec:fewGHz}

The perturbative calculations of Ref.~\cite{Gali2023} give positive zero-field splittings $D$ of 11.4~GHz for SnV$^0$ and 146~GHz for PbV$^0$, well above the operating frequencies of the cryogenic readers considered here (2.9 to 5~GHz, Sec.~\ref{sec:designs}). The rapid increase along the series is due to the spin-orbit contribution. The same calculation reproduces the measured splittings of SiV$^0$ and GeV$^0$ to within about 15\%, although the author points out that a self-consistent treatment would reduce the spin-orbit contribution for PbV$^0$. Whereas the measured splitting of GeV$^0$ (about 2.25~GHz) places the ordinary single-quantum transitions within reach of such readers, for SnV$^0$ and PbV$^0$ we consider a different transition. In an axial spin triplet, the zero-field splitting separates the $m_s=0$ state from the $m_s=\pm1$ pair, and a magnetic field along the defect axis splits this pair by twice the electron Zeeman frequency, independently of $D$. The magnetic dipole transition between the two states of the pair is forbidden for perfect alignment, whereas a transverse component of the static field mixes the spin states and gives this transition appreciable intensity for a suitable microwave polarization, as demonstrated for off-axis fields in NV$^-$ \cite{Patel2024}. We propose to search for this transition in SnV$^0$ and PbV$^0$ with the static field perpendicular to the defect axis.

We refer to the two highest and the two lowest levels of the triplet in a transverse field as the upper and lower pairs, respectively. Neglecting hyperfine interactions and strain, the spin Hamiltonian is $H/h=DS_z^2+\gamma_f\Bz S_x$, with $z$ along the defect axis. We then obtain the transverse resonance field of the upper pair, $B_\mathrm{up}=[f(f+D)]^{1/2}/\gamma_f$, where $f$ is the reader frequency and $\gamma_f=g\mu_B/h$ (Sec.~S5 and Fig.~S1 of the Supplementary Information). For $g=2$ and $f=2.899$~GHz we obtain 0.230~T for SnV$^0$ and 0.741~T for PbV$^0$, with squared spin matrix elements of 0.83 and 0.98, respectively, for a microwave field along the defect axis. At 4.5~K the population differences for the upper pair are 0.0097 for SnV$^0$ and 0.0045 for PbV$^0$. In a (001) diamond with $\Bz$ along [110], two of the four $\langle111\rangle$ axis families are perpendicular to the field. A deviation of $1^\circ$ from perpendicularity lowers the resonance field by 0.3~mT for SnV$^0$ and 11~mT for PbV$^0$ (Sec.~S5). For SnV$^0$, a reader operating above $D$ also gives access to the lower pair, e.g. at 0.269~T for the 15.13~GHz Au reader at room temperature.

In searching for these lines we would use the fields calculated for $g=2$ as starting points and cover the range allowed by the uncertainty in $D$. Since $B_\mathrm{up}$ varies only as $(f+D)^{1/2}$, this range is moderate: for $D$ within $\pm15$\% of the calculated value, the unsplit resonance of the upper pair of SnV$^0$ at 2.899~GHz lies between 0.216 and 0.243~T. Including the hyperfine interaction of \iso{121}{SnV}$^0$ as in Sec.~\ref{sec:examples} extends the range of calculated resonance fields to about 0.207--0.251~T. The spectra would be calculated including the remaining orientations, strain and the hyperfine and quadrupole interactions with \iso{121}{Sn} or \iso{209}{Pb}, since these interactions determine how the intensity is distributed over the individual components. The decay of a line with the nuclear half-life, together with its hyperfine pattern, would establish the involvement of Sn or Pb. To assign the line specifically to SnV$^0$ or PbV$^0$, we would then combine the angular dependence of the triplet with lattice-site measurements by EC and control of the charge state. For a line assigned in this way, the angular dependence gives the zero-field splitting and $g$ tensors and the temperature and power dependence constrain the relaxation times. As for SiV$^0$, these results would then guide the search for the optical transition (Sec.~\ref{sec:outlook}).

\section{Resonator geometries and sensitivity}
\label{sec:readers}

\subsection{On-line and flip-chip geometries}
\label{sec:geometries}

\begin{figure}[t]
\centering
\includegraphics[width=\textwidth]{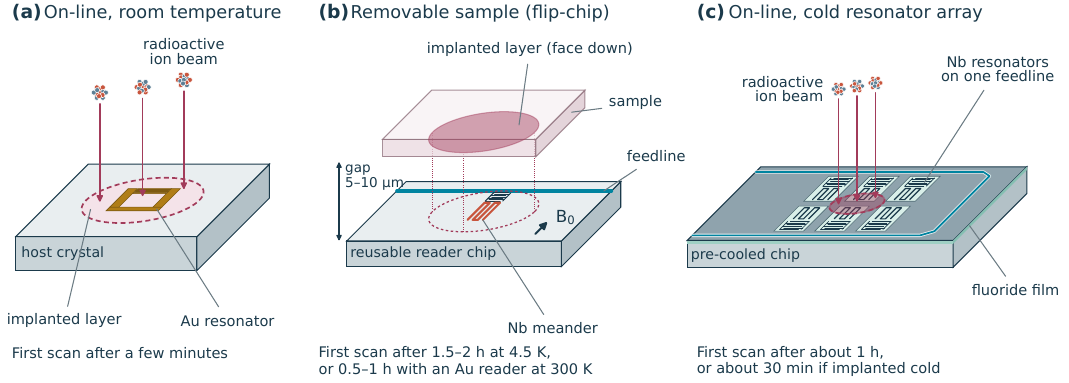}
\caption{Three ways of bringing a shallow implanted layer into the near field of a planar resonator (not to scale; the vertical dimensions are enlarged). (a) On-line, at room temperature: a gold loop-gap resonator is patterned on the host before implantation, the ions are implanted through the open areas, and the chip is transferred in vacuum to the measurement position. (b) Flip-chip: the sample is implanted and processed separately, and then mounted with the implanted face down on a reusable chip carrying a superconducting Nb resonator coupled to a feedline; the static field $\Bz$ is applied in the plane of the chip. (c) On-line, at low temperature: the intended array of Nb resonators on a common feedline, patterned on a fluoride film; resonators outside the beam spot serve as instrumental references. The line below each panel gives the estimated delay between the end of the implantation and the start of the first scan.}
\label{fig:geometries}
\end{figure}

In a planar resonator, the microwave magnetic field decays over a distance comparable to the width and spacing of the conductors, i.e. from a few to tens of \textmu m, whereas the implanted layer is tens of nm thick. The layer must therefore lie at the surface of the resonator chip or within a few \textmu m of it, which can be achieved by implanting the chip itself or by mounting an implanted sample face down on it (Fig.~\ref{fig:geometries}). In the on-line geometry [Fig.~\ref{fig:geometries}(a) and \ref{fig:geometries}(c)], the resonator is patterned on the host material before implantation, and the ions reach the host through the areas that are not covered by metal. After implantation, the chip would be moved in vacuum, with a transfer arm, from the implantation position to a measurement position at the beamline, where the magnet and (for low-temperature measurements) the cryostat would be located. We could thus start measuring shortly after implantation and repeat the implantation and measurement on the same chip. The short delay is particularly useful for isotopes with half-lives of the order of one hour or less and for centers that evolve after implantation.
In the on-line geometry, however, the resonator has to be fabricated on the host itself and must withstand any subsequent treatment of the sample. In diamond, for example, the formation of vacancy complexes may require annealing at 900--1200~$^\circ$C. With the flip-chip geometry [Fig.~\ref{fig:geometries}(b)] we can anneal the implanted sample in situ before breaking vacuum and then mount it on a reusable reader, fabricated and characterized independently. In this case, the coupling depends on the gap between the implanted face and the conductors, and annealing, venting and mounting delay the first spectrum.

Either geometry can be used with a normal-metal resonator at room temperature or with a superconducting resonator at liquid-helium temperature. With an on-line Au reader we can follow the centers at the temperature at which they form [Fig.~\ref{fig:geometries}(a)]. At 4.5~K, a superconducting resonator has a higher quality factor. In the on-line geometry [Fig.~\ref{fig:geometries}(c)], several resonators of different frequencies can be coupled to one feedline and read out in a single transmission measurement, so that resonators outside the beam spot can serve as instrumental references for those exposed to the beam.

Combining the two geometries with the two temperatures gives four measurement routes, which differ in the delay between the end of the implantation and the start of the first scan. For on-line measurements at room temperature [route (a)], the transfer takes a few minutes. For flip-chip measurements at 4.5~K [route (b)], in-situ annealing, venting, mounting and cooling in a closed-cycle cryostat with a top-loading probe take 1.5--2~h. In the on-line geometry at 4.5~K [route (c)], the delay is about 1~h if we implant at room temperature and cool the chip at the measurement position. For flip-chip measurements at room temperature [route (d)], in-situ annealing, venting and mounting take 0.5--1~h. Routes (a) to (c) correspond to the panels of Fig.~\ref{fig:geometries}. For route (c), implanting on a cooled stage and transferring the chip cold could reduce the delay to about 30~min, depending on the stage temperature attainable with the available thermal shielding and on the thermalization after the transfer.

\subsection{Resonator designs}
\label{sec:designs}

\begin{figure}[t]
\centering
\includegraphics[width=\textwidth]{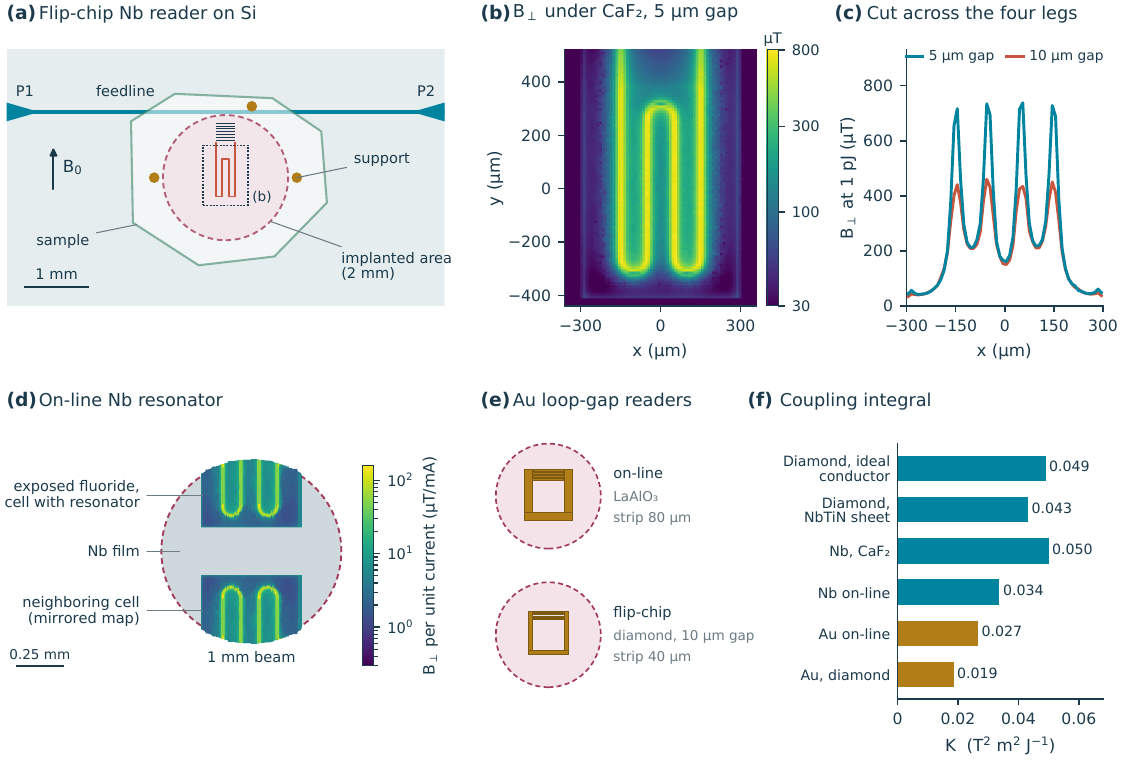}
\caption{Resonator designs and calculated microwave fields. (a) Flip-chip Nb reader (schematic; the central 4.1~mm of the 6~mm chip height is shown, with simplified launches, capacitor and meander): a meander inductor (orange) and an interdigitated capacitor (dark lines) are coupled to a feedline with ports P1 and P2; the sample (green outline) rests on three supports, with the implanted area (2~mm diameter) above the meander. (b) Microwave field perpendicular to $\Bz$, $\Bperp$, at the implanted layer of a CaF$_2$ sample (16~nm below its surface, gap of 5~\textmu m) in the region marked in (a), for a stored energy of 1~pJ; a few empty bins of the field map are filled with the nearest value for display. (c) $\Bperp$ across the four legs for the same CaF$_2$ sample at gaps of 5 and 10~\textmu m (mean of seven rows, 10~\textmu m apart), at equal stored energy. (d) On-line Nb resonator on a fluoride film: $\Bperp$ per unit current in the meander, 20~nm below the surface of the exposed fluoride, within a beam spot of 1~mm diameter (dashed circle). The map for a single resonator is mirrored in the lower window to illustrate the neighboring cell. (e) Au loop-gap resonators in the on-line version and in the flip-chip version for a diamond sample (opening of 300~\textmu m), with a beam spot of 1~mm diameter. (f) Coupling integral $K=\int\Bperp^2\,dA/U$ of the six readers of Table~S1 (teal: superconducting or ideal-conductor readers; gold: Au readers).}
\label{fig:readers}
\end{figure}

We calculated the microwave fields of resonator designs for each geometry by finite-element electromagnetic simulation \cite{Palace} (Fig.~\ref{fig:readers} and Table~S1, Secs.~S1 and~S4). We compare the designs using the coupling integral $K=\int \Bperp^2\,dA/U$, taken over the implanted area $A$ at the depth of the implanted layer, for a stored energy $U$ [Fig.~\ref{fig:readers}(f)], where $\Bperp$ is the component of the microwave field perpendicular to the static field $\Bz$. For uniform implantation and a resonance frequency $f_0$, $K$ determines the mean-square zero-point field at the spins, $\delta B^2=hf_0K/(4A)$, and therefore the coupling between one spin and one microwave photon.

For a gap of 5~\textmu m between the sample and the flip-chip reader [Fig.~\ref{fig:readers}(a)], the calculated resonance frequencies are 5.040~GHz for CaF$_2$ and 2.899~GHz for diamond, assuming ideal conductors. The loaded and coupling quality factors are $Q_L=368$ and $Q_c=515$ for CaF$_2$ and $Q_L=536$ and $Q_c=717$ for diamond.
For CaF$_2$, increasing the gap to 10~\textmu m reduces $K$ by 46\% [Fig.~\ref{fig:readers}(b) and \ref{fig:readers}(c)]. The more uniform field allows us to increase the incident power at the same mean saturation (Sec.~\ref{sec:sens}). This partly compensates for the reduction in $K$, so that the minimum number of detectable spins increases by only 13\% at fixed frequency and quality factors (Sec.~S4).
For diamond we also considered a lossless NbTiN sheet with a kinetic inductance of 1~pH per square and retuned the capacitor to give 2.876~GHz. For a lumped-element NbTiN resonator, M{\"u}ller et al.~\cite{Mueller2022} obtained internal quality factors above $10^5$ up to 4.8~K and, in a separate in-plane field sweep, up to 0.18~T. The losses at 4.5~K in the fields required for SnV$^0$ and PbV$^0$ (0.23 and 0.74~T) remain to be measured.

For the on-line Nb design with six resonators on a common feedline, we estimate the sensitivity from a full-wave model of a single resonator at about 4.2~GHz [Fig.~\ref{fig:readers}(d)]. For the Au loop-gap resonators [Fig.~\ref{fig:readers}(e)], the calculated frequencies are 14.44~GHz (on-line) and 15.13~GHz (flip-chip). Since we modeled these resonators without a feedline, we assume critical coupling in the sensitivity estimates.

The two flip-chip readers with ideal conductors give very similar values of $K$ (0.050 and 0.049~T$^2$\,m$^2$\,J$^{-1}$ over a spot of 2~mm diameter), compared to 0.043~T$^2$\,m$^2$\,J$^{-1}$ for the retuned NbTiN sheet and to values about two to three times smaller for the Au designs (0.027 and 0.019~T$^2$\,m$^2$\,J$^{-1}$). Note that a larger $K$ does not increase the sensitivity in proportion, since the spins closest to the conductor limit the power that can be used without saturation (Secs.~\ref{sec:sens} and \ref{sec:examples}).

\subsection{Temperature, detection mode and sensitivity}
\label{sec:sens}

Cooling increases the spin polarization, $p=\tanh(hf_0/2k_BT)$ for a spin-1/2 transition, and reduces the receiver noise. Longer relaxation times, however, reduce the microwave power at which the spins saturate. We compare the readers in unsaturated continuous-wave (CW) detection. For slowly relaxing centers we would also consider rapid passage or echo detection (Sec.~S4).

\begin{samepage}
To estimate the minimum number of detectable spins, $\Nmin$, we compare the change in transmission at the EPR resonance with the noise of the receiver (Sec.~S1). For a resonator side-coupled to a feedline, $N$ spins on resonance change the transmission $S_{21}$ by
\begin{equation}
\Delta S_{21}=\frac{2Q_L^2}{Q_c}\,\frac{N\,p\,g_s^2}{f_0\,W/2}, \qquad g_s^2=\gamma_f^2\,\frac{\delta B^2}{4},
\label{eq:signal}
\end{equation}
where $g_s$ is the root-mean-square coupling of one spin to one photon (in Hz), $\gamma_f=g\mu_B/h$ is the gyromagnetic ratio in frequency units and $W$ is the EPR linewidth (full width at half maximum, in Hz). We assume independent white noise in the two quadratures of $S_{21}$, with an rms amplitude of $(k_B\Tsys/2P\tau_p)^{1/2}$ in each, for an incident power $P$, a system noise temperature $\Tsys$ and an integration time $\tau_p$ per field point.
\end{samepage}

To reduce the effect of slow drift, we sample the same 81 field points first in forward and then in reverse order. Allowing 0.5~s for the field to settle on each of the 162 visits reduces the total integration time by 81~s for a given scan duration. For the single Lorentzian line of the spin-1/2 benchmark, the scan covers $\pm4W$ about resonance. The power $P$ is set so that the signal-weighted mean of the saturation parameter $\gamma_\omega^2B_1^2T_1T_2$ equals $s_0=0.1$, where $\gamma_\omega=2\pi\gamma_f$ and $B_1$ is the amplitude of the rotating field.

We define the expected signal-to-noise ratio $z$ as the expected fitted amplitude of a specified spectral template (shape, phase and position) divided by its standard error, after projecting out a linear baseline. We give $\Nmin$ for $z=2$ and $z=5$, denoted below by $2\sigma$ and $5\sigma$, respectively. For the spin-1/2 benchmark, combining the power constraint with the noise in the fitted amplitude gives
\begin{equation}
\Nmin=\frac{z}{\eta}\,\frac{8\pi^2\,W\,\kappa}{\gamma_\omega\,p\,Q_L}\left(\frac{A\,Q_c\,k_B\Tsys\,T_1T_2}{2\pi h^2f_0\,K\,s_0\,\tau}\right)^{1/2},
\label{eq:nmin}
\end{equation}
where $\tau=81\tau_p$ is the total integration time and $\kappa=\langle\Bperp^4\rangle^{1/2}/\langle\Bperp^2\rangle$ accounts for the nonuniformity of the microwave field over the implanted area in setting the power. For the Lorentzian line sampled as above, the root-mean-square amplitude of the complex signal after subtraction of the linear baseline is $\eta=0.3405$ times the peak amplitude before subtraction (Sec.~S1).

Cryogenic HEMT amplifiers can reach noise temperatures of a few K \cite{Schleeh2012}. For the cold readers we assume a system noise temperature of 10~K, compared to 600~K at room temperature (Table~S1, Sec.~S4).
We compare the readers for $g=2$ and one hour of elapsed time (3519~s of total integration time). For $W=5$~MHz and $T_1T_2=10^{-9}$~s$^2$, the ideal-conductor reader on diamond at 4.5~K ($\kappa=4.6$) would require $3.5\times10^{8}$ (2$\sigma$) to $8.8\times10^{8}$ (5$\sigma$) spins. At the latter threshold, the peak change in transmission is about $9\times10^{-6}$ of the transmission amplitude at resonance. For the on-line readers, the corresponding $5\sigma$ thresholds under the conditions of Table~S1 are $6.1\times10^9$ spins for Au [route (a)] and $3.5\times10^8$ for Nb [route (c)].
These thresholds refer to a line at a known field or to a known spectral pattern (Sec.~\ref{sec:examples}). For a stationary population at fixed noise, the $2\sigma$ threshold corresponds to 40\% of the number of spins, or 16\% of the total integration time, required for $5\sigma$. According to Eq.~(\ref{eq:nmin}), $\Nmin$ is proportional to the linewidth, and a hundredfold increase in $T_1T_2$ raises it by a factor of ten, while the same increase in total integration time lowers it by a factor of ten.

To check how closely the thermal-noise estimate can be approached, we applied the model to published room-temperature microresonators \cite{Narkowicz2005}, for which the calculated number of spins required is 3 to 10 times smaller than measured for a 200~\textmu m device and 14 to 42 times smaller for a 500~\textmu m device. Since the detection method (field modulation and lock-in detection), field distribution and noise bandwidth differ from those assumed here (Sec.~S1), this comparison is only indicative. In Table~S2 and Fig.~\ref{fig:sens}(a) we therefore also give the thresholds for ten times the reference noise. At fixed total integration time we would then need ten times as many spins for the same signal-to-noise ratio. With the same number of spins we would have to integrate a hundred times longer, provided that the population remains stationary and the noise remains white.

\subsection{Sensitivity in targeted measurements}
\label{sec:examples}

\begin{figure}[!t]
\centering
\includegraphics[width=\textwidth]{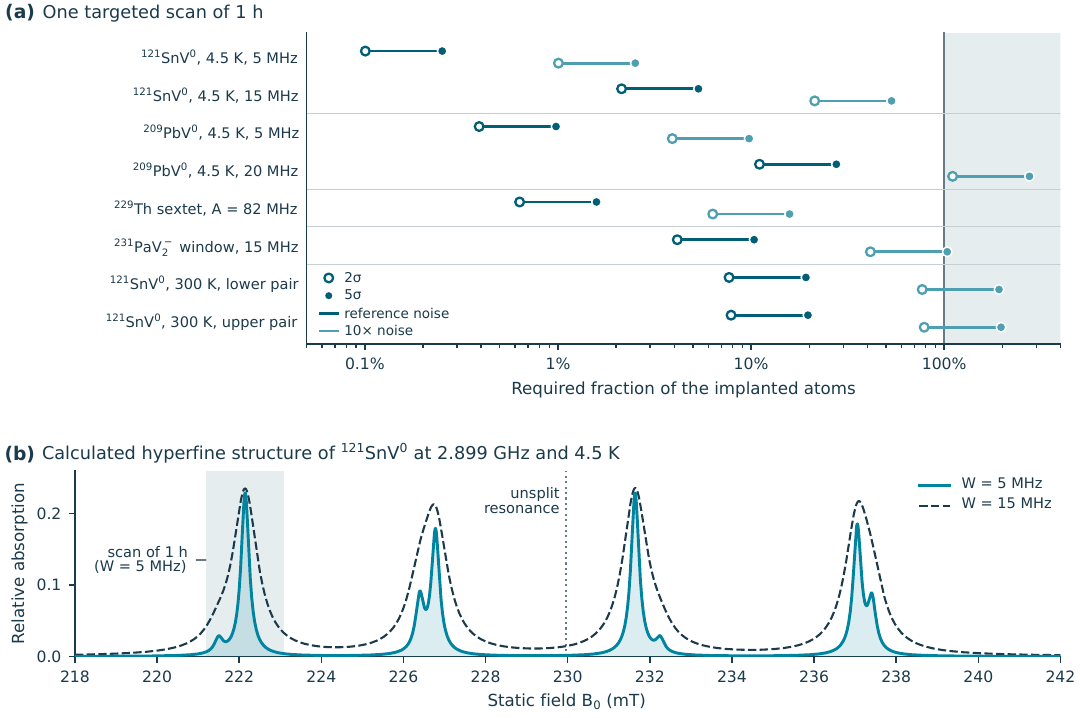}
\caption{Sensitivity estimates for a targeted 1~h scan at $10^{13}$~cm$^{-2}$. (a) Required fractions of implanted atoms in each center (Table~S2), assuming the ideal-conductor reference for diamond at 4.5~K. Open and filled symbols give the 2$\sigma$ and 5$\sigma$ thresholds, respectively, at the reference noise level (dark, $\Tsys=10$~K at 4.5~K and 600~K at 300~K) and at ten times this noise amplitude (light). The shaded region corresponds to fractions above 100\%. The group-IV examples in (a) assume unsplit lines. At 4.5~K we take $T_1T_2=10^{-10}$~s$^2$ for the 5~MHz lines and the Th sextet ($W=35$~MHz), $5\times10^{-9}$~s$^2$ for the broader Sn and Pb lines and $10^{-9}$~s$^2$ for Pa. At 300~K we take $T_1T_2=10^{-12}$~s$^2$ and $W=10$~MHz. (b) Calculated absorption of \iso{121}{SnV}$^0$ at 2.899~GHz and 4.5~K (ideal-conductor reference, two perpendicular axis families) with $|A_\parallel|=121$~MHz, $|A_\perp|=141$~MHz and no quadrupole interaction. The curves for $W=5$~MHz (solid) and 15~MHz (dashed) are each normalized to the peak of the unsplit line of the same width. The dotted line marks the unsplit resonance and the shading shows the 1~h scan of the lowest-field group for $W=5$~MHz.}
\label{fig:sens}
\end{figure}

For a given spin Hamiltonian and crystal orientation, we sum the changes in transmission at each field, weighting each transition by the population difference and the squared magnetic dipole matrix element (Sec.~S1). For \iso{121}{Sn} and \iso{209}{Pb} we also account for the decay during implantation, transfer and measurement (Sec.~S2). Table~S2 and Fig.~\ref{fig:sens}(a) give the fraction of implanted atoms required in each center to reach expected signal-to-noise ratios of 2 and 5 in a targeted 1~h scan. This fraction is the product of the structural yield and the fraction in the paramagnetic charge state. We discuss the estimates for Th and Pa together with their spectra in Secs.~\ref{sec:th} and \ref{sec:pa}, respectively.

For \iso{121}{SnV}$^0$ and \iso{209}{PbV}$^0$ at 4.5~K we consider the upper pair in the transverse geometry of Sec.~\ref{sec:fewGHz} on the flip-chip reader [route (b)]. For a spot of 2~mm diameter, a fluence of $10^{13}$~cm$^{-2}$ in 1~h requires an average beam intensity of $8.7\times10^7$ ions/s of the isotope of interest at the sample (Sec.~S2). After 1~h of implantation and a delay of 1.5~h, 95\% of the implanted \iso{121}{Sn} and 65\% of the implanted \iso{209}{Pb} remain at the start of the scan. The signal of the two perpendicular axis families, assumed to contain half of the centers, is calculated with the full $S=1$ Hamiltonian and the calculated distribution of the microwave field vector over the implanted area, which also sets the power for each transition (Sec.~S1). For a single unsplit line with $W=5$~MHz and $T_1T_2=10^{-10}$~s$^2$, the ideal-conductor reference gives a threshold of 0.10\% (2$\sigma$) to 0.25\% (5$\sigma$) of the implanted \iso{121}{Sn}. The higher threshold of 0.39--0.98\% for \iso{209}{Pb} results mainly from its faster decay and the smaller population difference of the upper pair (Sec.~\ref{sec:fewGHz}). For broader lines ($W=15$~MHz for Sn and 20~MHz for Pb) and slower relaxation ($T_1T_2=5\times10^{-9}$~s$^2$), the required fractions increase to 2.1--5.3\% for Sn and 11--28\% for Pb. At ten times the reference noise, even the lower of these two thresholds for Pb would exceed 100\%.

For the narrower lines the lossless retuned NbTiN sheet raises the thresholds by about 8\%. Film losses, particularly at 0.74~T, could have a larger effect. For example, a film quality factor $Q_\mathrm{film}=1000$ would raise the $5\sigma$ thresholds of the retuned reader (Table~S2) from 0.27 to 0.42\% for Sn and from 1.1 to 1.6\% for Pb at fixed field distribution and feedline coupling (Sec.~S5).
At 300~K, a targeted 1~h scan of either pair with the Au flip-chip reader would require about 8--20\% of the implanted \iso{121}{Sn} to form SnV$^0$, assuming an unsplit line with $W=10$~MHz and $T_1T_2=10^{-12}$~s$^2$ (Table~S2 and Sec.~S5).

In these estimates we have assumed a single unsplit line, whereas the hyperfine structure that provides the second label (Sec.~\ref{sec:radiotracer}) divides the signal among several lines. For SnV$^0$, we estimate the splitting from the hyperfine tensors calculated for \iso{117}{Sn} and \iso{119}{Sn} by Karim et al.~\cite{Karim2023Sn}. Scaling either tensor with $\mu/I$ \cite{Yordanov2020Sn} gives $|A_\parallel|\simeq121$~MHz along the defect axis and $|A_\perp|\simeq141$~MHz perpendicular to it for \iso{121}{Sn} ($I=3/2$). We neglect the nuclear quadrupole interaction since we have no estimate of the electric field gradient at the Sn site.
In the transverse geometry, $A_\perp$ largely determines the separation of the four groups of lines, which is approximately $|A_\perp|/\gamma_f=5.0$~mT. At 2.899~GHz the groups lie near 222, 227, 232 and 237~mT [Fig.~\ref{fig:sens}(b)]. Once we have located the lowest-field group, a targeted scan of 1~h on the ideal-conductor reference requires 0.43\% (2$\sigma$) to 1.1\% (5$\sigma$) of the implanted \iso{121}{Sn} to form SnV$^0$ for $W=5$~MHz and $T_1T_2=10^{-10}$~s$^2$, compared to 0.10--0.25\% for an unsplit line. For example, if 5\% of the implanted \iso{121}{Sn} formed SnV$^0$, the lowest-field group would reach an expected signal-to-noise ratio of 5 in 1~h for $T_1T_2$ up to about $2\times10^{-9}$~s$^2$, with the other parameters fixed at their reference values (Table~S2). For \iso{209}{Pb} ($I=9/2$), ten equally intense, well separated components would increase the threshold for a single component by a factor of ten.

The EC measurements on implanted \iso{121}{Sn} \cite{Wahl2020} illustrate why we would start with SnV$^0$ at 4.5~K. If the bond-centered fraction in the EPR samples were 30\%, as measured by EC after annealing at 920~$^\circ$C, about 4\% of these centers would have to be neutral for the lowest-field group to reach an expected signal-to-noise ratio of 5 on the ideal-conductor reference ($W=5$~MHz), compared to 0.8\% for an unsplit line. A similar search for PbV$^0$ requires both favorable spin properties and a reader that operates at 0.74~T.

The one-hour estimates apply once the position of a transition or a group of lines is known. In a first search, the uncertainty in the spin Hamiltonian determines the field range we need to cover at several crystal orientations and hence the number of scans. For \iso{121}{SnV}$^0$ at 2.899~GHz, the range of 0.207--0.251~T estimated in Sec.~\ref{sec:fewGHz} spans about 23 scan widths of 1.91~mT for $W=5$~MHz. For the same 5\% yield of SnV$^0$ and the reference value of $T_1T_2=10^{-10}$~s$^2$ (Table~S2), a scan centered on the lowest-field group would take about 4~min, including settling, for an expected signal-to-noise ratio of 5. At this rate, covering the range at one orientation would take about 1.6~h, before allowing for overlap between scans or for confirmation of a candidate line.
A candidate line found over this wider range must be reproduced in subsequent scans and meet a more stringent detection criterion that accounts for the number of fields and orientations explored. For the same 5\% yield, the expected signal-to-noise ratio in a 1~h scan of the lowest-field group would decrease from about 23 to about 6 over two half-lives of \iso{121}{Sn} (54~h), assuming that the line intensity follows the radioactive decay. For \iso{121}{Sn}, we would also follow the evolution of the EPR spectrum in a diamond implanted with a stable Sn isotope at the same energy and fluence and annealed under the same conditions. This comparison would help distinguish changes in intensity associated with radioactive decay from those due to the evolution of implantation-induced defects. The hyperfine structure and, where the half-life permits, the decay of the line then provide independent tests of its origin. For the long-lived isotopes \iso{229}{Th} in fluorides and \iso{231}{Pa} in diamond, we would therefore rely primarily on the hyperfine structure.

\section{Th-related spin centers in fluorides}
\label{sec:th}

The nuclear transition of \iso{229}{Th} has been excited with vacuum-ultraviolet lasers in Th-doped fluoride crystals \cite{Tiedau2024,Elwell2024,ZhangC2024}, the host materials of the proposed solid-state nuclear clock \cite{Peik2003,Peik2021}. In CaF$_2$, Th is expected to be incorporated as Th$^{4+}$ with charge-compensating defects \cite{Dessovic2014}. Since Th$^{4+}$ has a closed electron shell, a paramagnetic center involving Th requires a change in charge state or an unpaired spin on a nearby defect. Appreciable hyperfine coupling of the electronic spin to the Th nucleus could allow electronic readout of the \iso{229}{Th} isomer \cite{Pereira2026}. We therefore consider how to identify such centers by EPR and measure the coupling with the nucleus in its ground state.
Our EC measurements at ISOLDE indicate that a large fraction of the \iso{229}{Ac} and \iso{231}{Th} atoms in CaF$_2$ single crystals occupy substitutional Ca sites \cite{Verlinde2019,Kraemer2023}. In two 50~nm thick epitaxial CaF$_2$ films on Si, we obtained Ca-substitutional fractions of about 60\% in the as-implanted state using a mass-231 beam \cite{Elskens2026}. The fraction of Th atoms that form paramagnetic centers remains to be determined.

The hyperfine constant of the free \iso{229}{Th}$^{3+}$ ion in its $5F_{5/2}$ ground state is 82~MHz \cite{Campbell2011,Zitzer2025}. We use this value as a reference, since the crystal field and the localization of the unpaired electron can change the coupling appreciably. If most of the spin density is on a neighboring site, the coupling could be smaller than the linewidth (Sec.~S6).

\begin{figure}[t]
\centering
\includegraphics[width=\textwidth]{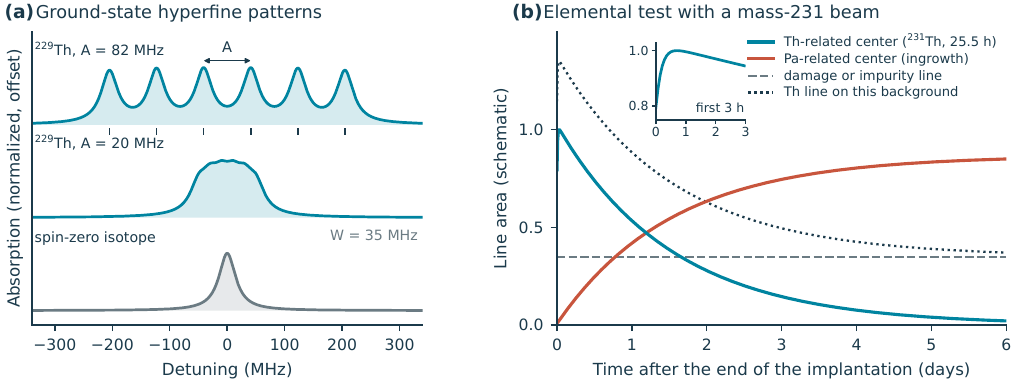}
\caption{Isotope and elemental tests for Th-related centers in fluorides (model calculations). (a) Normalized absorption of a center coupled to \iso{229}{Th} ($I=5/2$) in its ground state, for an equal-weight sextet with a hyperfine spacing $A=82$~MHz (the free-ion value of Th$^{3+}$; vertical marks: line positions) and $A=20$~MHz, compared to the same center with a spin-zero isotope, for a linewidth $W=35$~MHz. We assume a single magnetic orientation and unresolved hyperfine structure due to the surrounding \iso{19}{F} nuclei. (b) Schematic line areas after an implantation of 1~h with a mass-231 beam (here pure \iso{231}{Ra}), for a center containing \iso{231}{Th}, which is fed by the decay of \iso{231}{Ra} and \iso{231}{Ac} after the end of the implantation and decays with a half-life of 25.5~h (inset: first 3~h), a center formed by the daughter \iso{231}{Pa}, a damage or impurity line that does not follow the decay, and the Th line superimposed on such a background (dotted line). The amplitudes are arbitrary and assume constant formation fractions.}
\label{fig:th}
\end{figure}

A line that appears after implantation could also arise from an impurity in the host or from implantation damage, as in the case of trapped holes in irradiated fluorides \cite{Beaumont1970,Hayes1974}. To establish which lines are associated with Th, we would use isotope substitution and radioactive decay (Fig.~\ref{fig:th}). For each candidate center, the angular dependence of the spectrum would give the $g$ and hyperfine tensors. In addition to the linewidth and the fraction of implanted atoms in the center, we would measure the power dependence of the signal up to saturation and the temperature dependence of both the signal and the relaxation times.

The first test uses the nuclear spin. In samples implanted with a mass-229 beam, the Th atoms are produced by the decay of the implanted precursors, mainly \iso{229}{Ra} (4.0~min), through \iso{229}{Ac} (62.7~min) \cite{Nubase26}. After allowing these precursors to decay (e.g. 10~h, corresponding to nearly ten half-lives of \iso{229}{Ac}), we can study the samples off-line on the 5.040~GHz flip-chip Nb reader.
In the high-field limit, a single effective electronic doublet coupled to \iso{229}{Th} ($I=5/2$) gives six equally spaced components if the hyperfine coupling is isotropic and the nuclear quadrupole interaction is negligible. For the same center with a spin-zero Th isotope, the hyperfine splitting due to Th would disappear [Fig.~\ref{fig:th}(a)]. The quadrupole interaction can, however, be appreciable. For example, the electric field gradient measured at a Th$^{4+}$ site in CaF$_2$ at 150~K corresponds to $eQV_{zz}/h\simeq820$~MHz \cite{ZhangC2024,Higgins2025}. The field gradient at a paramagnetic center may differ appreciably, since an unpaired $5f$ electron can itself contribute to the gradient. If the quadrupole interaction mixes the nuclear spin projections, the number, positions and intensities of the lines depend on the field orientation, and angular measurements may also constrain the quadrupole tensor (Sec.~S1).

For the spin-zero reference we can readily implant \iso{232}{Th} in Leuven using a natural thorium source. Since the local environment of \iso{229}{Th} may depend on the precursor decays and any subsequent annealing, we could more closely match the preparation by implanting mass-229 and mass-230 beams under the same conditions. The latter gives \iso{230}{Th} ($I=0$) through the successive $\beta^-$ decays of \iso{230}{Ra} (93~min) and \iso{230}{Ac} (122~s) \cite{Nubase26,Kraemer2023}. We would use blanks subjected to comparable implantation damage and thermal treatment without Th to determine the background.

For the long-lived \iso{229}{Th}, we take a constant population of $3.1\times10^{11}$ atoms in a spot of 2~mm diameter. For $g=2$ and an equal-weight sextet with $A=82$~MHz, $W=35$~MHz and $T_1T_2=10^{-10}$~s$^2$, a targeted scan of 1~h with the CaF$_2$ reader ($\kappa=4.5$) would require $2.0\times10^{9}$ (2$\sigma$) to $5.0\times10^{9}$ (5$\sigma$) Th atoms in the center, i.e. 0.63--1.6\% of the implanted atoms (Table~S2). For a known pattern, including the quadrupole interaction estimated from the field gradient at the Th$^{4+}$ site changes the number of centers required for this sextet by a factor of 0.63 to 1.23, depending on the field orientation (Sec.~S1). For $A=20$~MHz, however, the six components overlap to form a single envelope of width about 124~MHz at half maximum, compared to 35~MHz for one component. Fewer spins would then be needed ($8.3\times10^{8}$ to $2.1\times10^{9}$), but establishing the coupling to Th would rely on the angular dependence of the width and on comparison with the spin-zero isotopes.
The linewidth and relaxation times of Th-related centers have not been measured. At fixed linewidth, a tenfold increase in $T_1T_2$ would raise the required fractions by a factor of about three [Eq.~\eqref{eq:nmin}].

Once we have identified a candidate line in the long-lived isotopes, the decay of \iso{231}{Th} ($I=5/2$) to \iso{231}{Pa} ($I=3/2$) provides a second test. Given the element dependence of ionization and extraction from the target, we expect the mass-231 beam used in our experiments to have consisted predominantly of \iso{231}{Fr} and \iso{231}{Ra}, as was the case for the corresponding isotopes at mass 229 \cite{Kraemer2023}. The successive decays of \iso{231}{Ra} (103.9~s) and \iso{231}{Ac} (7.5~min) \cite{Nubase26} continue to populate \iso{231}{Th} after implantation. For example, after a 1~h implantation of pure \iso{231}{Ra}, the Th population reaches its maximum about 40~min after the end of implantation and then decreases as the Pa population grows [Fig.~\ref{fig:th}(b)]. To follow the initial ingrowth of \iso{231}{Th}, we would use shorter implantations and start measuring on the directly implanted chip as soon as cooling permits (Sec.~\ref{sec:geometries}). The 25.5~h half-life of \iso{231}{Th} allows us to follow its decay in repeated flip-chip measurements over several days. At low beam intensities, longer implantations and longer integration times may be needed.

A decrease in line area with the half-life of \iso{231}{Th} would indicate the involvement of Th, whereas an increase with the same time constant would suggest a Pa-related center. Once the precursors have decayed, however, the two populations add up to a constant, so that a Th line, a Pa line and a constant background at the same field cannot be separated in a single time trace [dotted line in Fig.~\ref{fig:th}(b)]. If the hyperfine structure is resolved, we could also distinguish \iso{231}{Th} ($I=5/2$) from \iso{231}{Pa} ($I=3/2$) by their nuclear spins, independently of the time dependence of the signal.
We would compare the early spectra with those recorded after \iso{231}{Th} has decayed and use the blanks described above to determine the background. For a given center, the $g$ tensor and angular dependence should be consistent across samples containing \iso{229}{Th}, \iso{230}{Th}, \iso{231}{Th} and \iso{232}{Th}, with the nuclear terms fitted independently for each isotope. Once the center has been identified, its measured hyperfine coupling, linewidth and relaxation times would help us assess its suitability for the readout proposed in Ref.~\cite{Pereira2026}. With freshly implanted samples, we could then investigate whether the center forms promptly and whether the isomer survives long enough for readout.

\section{Protactinium and actinium in diamond}
\label{sec:pa}

Nuclei with octupole deformation, such as \iso{229}{Pa} and several isotopes of Ac, are expected to be sensitive probes of symmetry-violating nuclear moments. Proposals to search for such moments with nuclei embedded in a crystal \cite{Singh2019,Ramachandran2023}, in particular in diamond \cite{Morris2024}, motivate the study of the defects formed by these elements. Density functional calculations predict that Pa forms a stable complex with two vacancies (PaV$_2$), with a polar twofold axis ($C_{2v}$), and that its singly and doubly negative charge states have $S=1$ and $S=1/2$ ground states, respectively \cite{Morris2024}. An experimental prerequisite for studying the response of such complexes to an electric field is to establish whether they form upon implantation and in which charge states. Since a spin-dependent optical cycle has yet to be identified, we propose to use EPR to determine the spin Hamiltonians and relaxation times of the paramagnetic centers. We would first study our existing \iso{231}{Pa}-implanted diamonds off-line on the flip-chip reader. The chemistry of \iso{231}{Pa} ($I=3/2$) is the same as that of \iso{229}{Pa}, but its long half-life precludes following its decay. We would therefore use the hyperfine structure and control samples to identify Pa-related lines. The electronic spin and the angular dependence of the spectrum would then allow us to test the assignment to PaV$_2^-$ or PaV$_2^{2-}$.
A fresh mass-231 implantation would also allow us to follow the ingrowth of \iso{231}{Pa} (Sec.~\ref{sec:th}). If the center forms promptly without further annealing, its EPR lines should grow in with the 25.5~h half-life of \iso{231}{Th} once the shorter-lived precursors have decayed.

\begin{figure}[t]
\centering
\includegraphics[width=\textwidth]{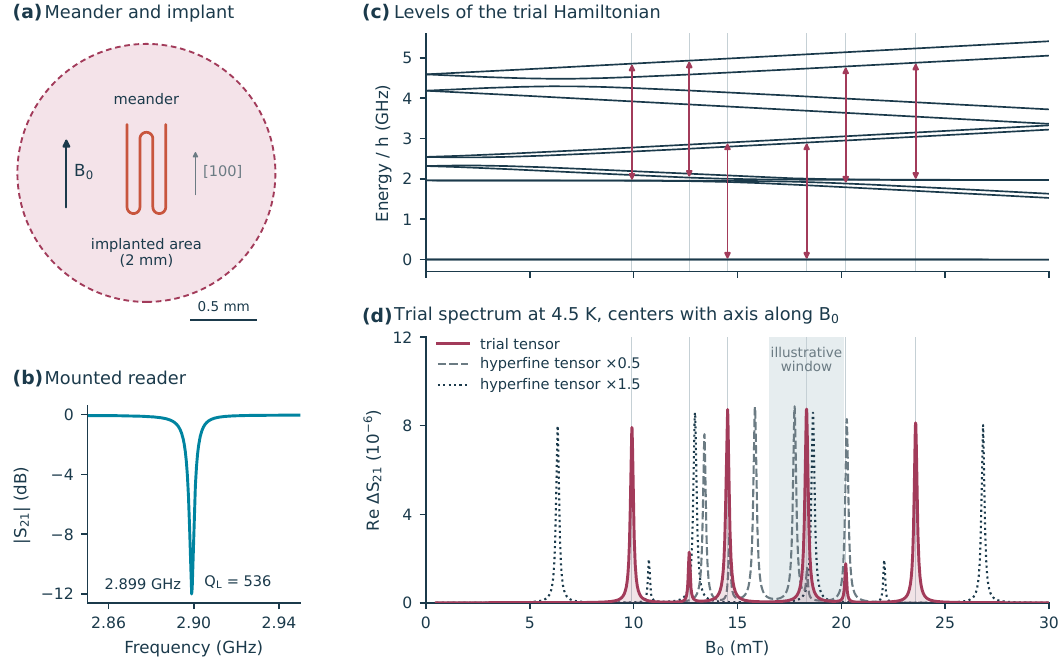}
\caption{Flip-chip reader for implanted diamond and spectrum of a trial Pa-related center. (a) Meander of the reader, which could be fabricated in Nb, below the implanted area (gap of 5~\textmu m), with $\Bz$ along the legs and along [100] in diamond (for the group-IV examples of Sec.~\ref{sec:fewGHz}, $\Bz$ is along [110] instead). (b) Feedline transmission calculated for the ideal-conductor reference with the sample mounted. (c) Energy levels of the trial Hamiltonian of a \iso{231}{PaV}$_2^-$ center with the static field along its twofold axis, using the calculated electronic parameters of Ref.~\cite{Morris2024} and the hyperfine tensor scaled as described in Sec.~S3; the arrows mark the dominant transitions of the six maxima in (d), which is plotted on the same field axis (thin vertical lines: fields of these maxima). (d) Contribution of the centers with axis parallel or antiparallel to $\Bz$, assumed to represent one third of the active centers, for a fluence of $10^{13}$~cm$^{-2}$ with 10\% of the implanted Pa in this center, a linewidth of 5~MHz and a temperature of 4.5~K, for the trial hyperfine tensor and for the same tensor multiplied by 0.5 (dashed line) and 1.5 (dotted line); the shaded region is the window used in Table~S2.}
\label{fig:pa}
\end{figure}

Figures~\ref{fig:pa}(a) and \ref{fig:pa}(b) show the four legs of the meander (10~\textmu m wide, at a pitch of 100~\textmu m) beneath the implanted area and the calculated transmission with the diamond mounted at a gap of 5~\textmu m. The capacitor of this reader (the ideal-conductor reference of Sec.~\ref{sec:designs}) was dimensioned for a resonance at 2.899~GHz, somewhat above the zero-field level spacings of 2.32 and 2.51~GHz obtained from the tensor calculated for PaV$_2^-$ \cite{Morris2024}. At this frequency, several transitions of the trial center are resonant at fields of 10 to 25~mT [Fig.~\ref{fig:pa}(c)], where the demands on the superconducting film and on the field homogeneity are modest.
In practice, we would select the field range using the measured resonance frequency of the mounted reader, since the last mesh refinement changed the calculated frequency by 14~MHz, i.e. by about 2.6 loaded linewidths ($Q_L=536$).

For the trial spectrum of \iso{231}{PaV}$_2^-$ ($S=1$, $I=3/2$), we take the largest principal value of the zero-field splitting tensor along the twofold axis (Sec.~S3). Assuming equal nuclear magnetic moments, we scale the calculated \iso{229}{Pa} hyperfine tensor by $5/3$ for \iso{231}{Pa} ($\mathbf{A}\propto\mu/I$).
In this trial calculation, the quadrupole interaction separates the nuclear levels into two doublets about 2.0~GHz apart, comparable to the reader frequency, and mixes the projections $m_I$ of the nuclear spin, whereas the hyperfine interaction mixes electronic and nuclear states. The degree of mixing varies across the spectrum, giving a more complex pattern than a hyperfine quartet. For a $C_{2v}$ complex with its twofold axis along $\langle100\rangle$, $\Bz$ along [100] and an equal population of the six directed $\langle100\rangle$ axes, one third of the centers have their axis parallel or antiparallel to $\Bz$, and these centers produce six lines between 10 and 24~mT for the trial tensor [Fig.~\ref{fig:pa}(d)].
The positions and even the number of these lines depend strongly on the assumed tensors. If either of the other principal axes coincides with the twofold axis, the resonances of this family lie between about 20 and 50~mT (Sec.~S3). We would therefore search over tens of mT at several orientations of $\Bz$ and fit the observed spectra with the tensors as free parameters.

To estimate the sensitivity, we use the 3.6~mT window centered at 18.3~mT in Fig.~\ref{fig:pa}(d), with the same assumed number of implanted atoms as for \iso{229}{Th} ($3.1\times10^{11}$ in a spot of 2~mm diameter). Since the linewidths of Pa-related centers in diamond are unknown, we take $W=15$~MHz and, for comparison, the more favorable value of 5~MHz used for diamond in Table~S1. We use the same saturation criterion as for the group-IV centers.
For $W=15$~MHz and $T_1T_2=10^{-9}$~s$^2$ at 4.5~K, a 1~h scan would require $4.3\times10^{9}$ or $1.1\times10^{10}$ centers in the selected family for an expected signal-to-noise ratio of 2 or 5, respectively. If one third of the centers contribute, the required fractions are 4.1\% and 10\%, falling to 1.9\% and 4.8\% for $W=5$~MHz. At ten times the reference noise, even a yield of 100\% would give $z<5$ for $W=15$~MHz (Table~S2). Lowering the temperature to 0.3~K would increase the equilibrium polarization, but the gain would depend on the thermalization of the spins and on the relaxation times, since at fixed noise the required number of centers scales as $(T_1T_2)^{1/2}$ (Sec.~\ref{sec:sens}). We therefore take 4.5~K as the starting temperature.

Atomic and molecular Ac beams at ISOLDE \cite{Jajcisinova2024,Au2025} would allow similar studies of \iso{227}{Ac} and \iso{225}{Ac} with the same reader and search procedure. Since the Pa parameters cannot be assumed to apply to Ac, we would determine the charge states and spin localization of the Ac-related centers independently. For either element, we would then search for optical transitions on the same samples by PL and photoluminescence excitation spectroscopy, using control samples implanted with other elements to produce comparable damage.

\section{Conclusion}
\label{sec:outlook}

We have examined the feasibility of combining on-chip EPR with radioactive ion beams at ISOLDE. The time dependence of the EPR signal during radioactive decay and the hyperfine interaction with the implanted nucleus would allow us to identify the element involved in a paramagnetic defect. Our calculations indicate that, under favorable conditions, a known transition could be detected even if only a small fraction of the implanted atoms formed the center.

In a first experiment with \iso{121}{Sn} in diamond at 4.5~K, we would look for a decay of the EPR intensity with the 27~h half-life of \iso{121}{Sn} and for a hyperfine structure consistent with its nuclear spin. For \iso{209}{Pb}, the shorter half-life (3.2~h) and the smaller population difference of the upper pair would both reduce the signal (Sec.~\ref{sec:examples}). The corresponding experiment would also require a reader with a field-resilient film such as NbTiN, shown to operate at 0.74~T (Sec.~\ref{sec:designs}).
At a fluence of $10^{13}$~cm$^{-2}$, a targeted 1~h scan of the lowest-field hyperfine group of \iso{121}{SnV}$^0$ at 4.5~K would require 0.43--1.1\% of the implanted \iso{121}{Sn} to form the center for an expected signal-to-noise ratio of 2 to 5 [Fig.~\ref{fig:sens}(b), ideal-conductor reference, $W=5$~MHz and $T_1T_2=10^{-10}$~s$^2$]. The required fractions would be comparable for the narrower unsplit line of \iso{209}{PbV}$^0$ and the \iso{229}{Th} sextet, and higher for the trial Pa window (Table~S2). Broader lines, slower relaxation or higher noise could increase these fractions by one to two orders of magnitude. An initial search would take longer, depending on the field range and the number of orientations to be covered (Sec.~\ref{sec:examples}).

For the long-lived isotopes (\iso{229}{Th}, \iso{230}{Th} and \iso{232}{Th} in fluorides and \iso{231}{Pa} in diamond), we could start with an off-line flip-chip reader, without further beam time after implantation. We would compare \iso{229}{Th} with the two spin-zero isotopes in fluorides and use the hyperfine structure of \iso{231}{Pa} to identify Pa-related centers in diamond before extending the study to Ac.
To exploit the decay of \iso{121}{Sn}, \iso{209}{Pb} and \iso{231}{Th}, we could install a reader station at ISOLDE. This would allow us to anneal the samples in situ and begin measuring within 0.5--2~h, depending on the measurement temperature [routes (b) and (d), Sec.~\ref{sec:readers}]. For centers that form or evolve within tens of minutes after implantation, we would implant directly into the resonator chip and transfer it in vacuum to the measurement position.

To select the superconducting film for the diamond reader, we would measure the resonance frequency and quality factor of the mounted readers as a function of field, alignment and power at 4.5~K (Sec.~S4). For SnV$^0$, we could also consider a reader operating at 15~GHz and 4.5~K. This would bring the lower pair into resonance at 0.263~T, with a population difference 5.7 times that of the upper pair at 2.899~GHz. We have not simulated such a reader (Sec.~S5).

By following the isotope dependence of the EPR spectrum, we could associate an electronic spin state with a particular element even before identifying an optical transition. The implantation and annealing conditions that favor this state would guide the choice of samples for PL and excitation spectroscopy. The spin Hamiltonian, if determined by EPR, would then specify the microwave frequencies and field orientations at which optically detected magnetic resonance (ODMR) could test whether a given optical line originates from the same defect.

\section*{Acknowledgments}
This work was funded by the Fonds voor Wetenschappelijk
Onderzoek, Vlaanderen (FWO, Flanders, G039624N, I001323N, G0BHF26N)
and by KU Leuven (\href{https://research.kuleuven.be/portal/en/project/3E221428}{\nolinkurl{IBOF/23/065}}).

\par\smallskip\noindent\textbf{Data availability.} The numerical data and scripts used to calculate the microwave fields, EPR spectra, decay curves and detection thresholds are available from the corresponding author on reasonable request.

\par\smallskip\noindent\textbf{Use of artificial intelligence.} During the preparation of this article, the author used ChatGPT and Codex (OpenAI) and Claude (Anthropic) to assist with drafting and revising the manuscript, writing and checking the numerical scripts and preparing the figures. The author reviewed and verified the resulting text, scripts and figures and takes full responsibility for the content of this article.

\par\smallskip\noindent\textbf{Competing interests.} The author declares that he has no competing interests.

\renewcommand{\bibfont}{\linespread{0.97}\selectfont}
\setlength{\bibsep}{1.6pt plus 0.4pt minus 0.4pt}
\bibliographystyle{unsrtnat}
\bibliography{refs}

\end{document}

\maketitle

\section{Sensitivity estimate}
\label{app:sens}

\paragraph{Conventions.} We use peak phasor amplitudes with the time dependence $\exp(-i\omega t)$ (the fields of the readers for diamond were conjugated once from the convention $\exp(+i\omega t)$ of the solver), the total time-averaged stored energy and the dissipative coupling quality factor of a symmetrically coupled feedline. In chip coordinates, $y$ is the direction of the static field and $z$ the normal to the chip [for the Au reader on diamond, $(x,y,z)=(-y_s,x_s,z_s)$ in terms of the solver axes]. Frequencies and couplings are in Hz, with $\gamma_f=g\mu_B/h$ in Hz/T, and $\gamma_\omega=2\pi\gamma_f$ is used where an angular frequency is required. The power is set by the signal-weighted mean of the local saturation parameter. We calculate the signal to first order in the spin susceptibility and neglect the residual local saturation and power broadening.

\paragraph{Resonator and spins.} For a resonator with loaded and coupling quality factors $Q_L$ and $Q_c$, side-coupled to a feedline, an incident power $P$ at resonance stores an energy $U=2Q_L^2P/(Q_c\,2\pi f_0)$, i.e. $n_\mathrm{ph}=U/hf_0$ photons. We normalize the field $\mathbf{B}$ at the implanted layer to the stored energy $U_m$ of the mode. In addition to the electric and magnetic volume energies, $U_m$ includes the reactive energy of the conductor sheet, counted once, for the NbTiN sheet and the Au reader on diamond. For the on-line Au resonator we use only the volume energies, a convention that would increase $K$ by 0.7\% if applied to the Au reader on diamond. The normalization gives the zero-point field $\mathbf{b}=(hf_0/4U_m)^{1/2}\,\mathbf{B}$ and its covariance matrix over the uniformly implanted area $A$, $\mathbf{C}=\langle\mathbf{b}\mathbf{b}^\dagger\rangle$, with $\delta B^2=C_{xx}+C_{zz}=hf_0K/(4A)$. For a spin-1/2 transition, the coupling of one spin to one photon is $g_s=\gamma_f\,\delta B/2$, and the amplitude of the rotating component of the linearly polarized field is $B_1=\sqrt{n_\mathrm{ph}}\,\delta B$. The values of $\delta B$ are 87 and 81~pT for the flip-chip reader on diamond (ideal conductors and retuned NbTiN sheet), 115~pT for the Nb reader on CaF$_2$ (2~mm spot), 374~pT for the on-line Nb resonator (its own window), and 311 and 243~pT for the Au on-line (exposed area) and flip-chip (1~mm spot) readers.

\paragraph{Signal.} In linear response, $N$ spins with polarization $p$ and a Lorentzian line of full width $W$ change the transmission by $\Delta S_{21}(\Delta)=(2Q_L^2/Q_cf_0)\,N\,p\,g_s^2/(W/2-i\Delta)$, where $\Delta=f_0-f_s$ (in Hz) is the detuning of the resonator from the spin transition at $f_s$. For centers with $S>1/2$ or with hyperfine and quadrupole structure, the same expression is summed over all transitions $i\rightarrow j$ (at $f_{ij}$), with the population difference $p_i-p_j$ and the mean squared coupling $\langle|g_{ij}|^2\rangle=\mathbf{m}_{ij}^\dagger\,\mathbf{C}\,\mathbf{m}_{ij}$, where $\mathbf{m}_{ij}$ is the matrix element of the magnetic moment (in Hz/T, i.e. $\gamma_f\langle i|\mathbf{S}|j\rangle$ for an electron spin).

\paragraph{Noise and detection threshold.} The noise in each quadrature of $S_{21}$, for an integration time $\tau_p$ per field point (including both visits), is $\sigma=(k_B\Tsys/2P\tau_p)^{1/2}$. We sample $n_p=81$ field points as described in Sec.~3.3. The number of spins required for an expected signal-to-noise ratio $z$ ($\Nmin$ in the main text) is $N_z=z\sigma/\|\Pi\mathbf{s}\|$, where $\mathbf{s}$ is the vector of the complex signals per spin at the $n_p$ points and $\Pi$ removes a complex constant and slope. For a single Lorentzian line sampled over $\pm4W$, $\|\Pi\mathbf{s}\|=\eta\sqrt{n_p}\,|\Delta S_{21}(0)|/N$ with $\eta=0.3405$. If excess phase noise makes it preferable to use only the absorptive quadrature, the required number of spins increases by a factor of 1.34 for this line, at unchanged noise in that quadrature.
For Gaussian noise and a specified template, $z=5$ corresponds to a 50\% probability of exceeding $5\sigma$ and a 98\% probability of exceeding $3\sigma$. For a search, we would determine the detection threshold from the distribution of the largest fitted amplitude in noise-only scans over the same fields, orientations and templates.

\paragraph{Power.} For the spin-1/2 benchmark, the power is set so that the saturation parameter is $s_0=\gamma_\omega^2\kappa^2n_\mathrm{ph}\,\delta B^2\,T_1T_2=0.1$, where $\kappa^2=\langle\Bperp^4\rangle/\langle\Bperp^2\rangle^2$ for a uniformly implanted area accounts for the fact that most of the signal originates near the conductors (Table~\ref{tab:readers}). For the reference conditions of Table~\ref{tab:readers}, this corresponds to $P=-91$~dBm for the reader on diamond (both models), $-86$~dBm for the reader on CaF$_2$, $-102$~dBm for the on-line Nb resonator, and $-42$ and $-35$~dBm for the Au on-line and flip-chip readers. Since $s_0$ is a weighted mean, the local saturation parameter is larger where the field is strongest (about 0.3 above the legs of the reader on diamond and 0.4 for the Au reader on diamond). Weighting the response by $1/(1+s)$ would lower the signal by 7--9\%.
Combining these expressions, with $\tau=n_p\tau_p$, gives Eq.~(2) of the main text.

\paragraph{Centers with several transitions.} For the neutral group-IV centers, we diagonalize $H/h=D(\mathbf{S}\cdot\mathbf{n})^2+\gamma_f\Bz S_y$ for the two perpendicular axes $\mathbf{n}=(\sqrt{2/3},0,\pm1/\sqrt3)$ (chip coordinates) at 81 fields centered on the selected resonance, and sum the response of the three pairs of levels and of the two families. For each transition, $\langle|g_{ij}|^2\rangle$ and $\langle|g_{ij}|^4\rangle$ follow from the second and fourth moments of the zero-point field vector over the implanted area, i.e. for the polarization that drives that transition.
The power is set by $n_\mathrm{ph}=s_0/(16\pi^2T_1T_2R)$, where $R$ is the largest value of $\langle|g_{ij}|^4\rangle/\langle|g_{ij}|^2\rangle$ among the transitions within $3W$ of $f_0$ at any of the sampled fields, which limits the signal-weighted saturation of the most strongly driven contribution to $s_0$ and reduces to the spin-1/2 expression for $g_{ij}\propto\Bperp$. For the ideal-conductor reference, the corresponding nonuniformity factor $\langle|g_{ij}|^4\rangle^{1/2}/\langle|g_{ij}|^2\rangle$ is 5.5 for the upper pair of SnV$^0$ and 6.1 for PbV$^0$ (compared to $\kappa=4.6$ for $\Bperp$). The weaker coupling of the two oblique families is discussed in Sec.~S5. The required fraction of the implanted atoms is obtained by dividing $N_z$ by half of the number of implanted atoms (the two perpendicular families), by the fraction remaining at the start of the scan [Eq.~(\ref{eq:frac})] and by the decay factor of Eq.~(\ref{eq:decayscan}). We use the same procedure for the Au flip-chip reader at 300~K. For the two perpendicular axis families, the corresponding nonuniformity factors are 2.6 and 2.8 for the upper pair and 2.9 and 2.5 for the lower pair.

For \iso{121}{SnV}$^0$ [Fig.~4(b)] we add $\mathbf{S}\cdot\mathbf{A}\cdot\mathbf{I}-[\mu/(Ih)]\Bz I_y$ to $H/h$, with $\mu=+0.698\,\mu_N$ \cite{Yordanov2020Sn}. We use the sum of the contact and dipolar terms in Table S5 of Ref.~\cite{Karim2023Sn} for both components, in the principal axes of Table S11 of the same work. The axial values for \iso{117}{Sn} and \iso{119}{Sn} (519 and 543~MHz) differ by about 1\% from those in Table~I of the same work (525 and 550~MHz). After isotope scaling we use $A_\parallel=-121$~MHz and $A_\perp=-141$~MHz, assuming the overall sign, and sum the electronic response over all pairs of the 12 thermally populated levels. For $W=5$~MHz we center the 81 fields at 222.14~mT and convert $\pm4W$ to field using the slope of the unsplit transition (20.96~MHz/mT). Reversing the overall sign of the tensor, scaling it by 0.85, varying $A_\perp$ by $\pm50$\% or adding an axial term $P[(\mathbf{I}\cdot\mathbf{n})^2-I(I+1)/3]$ with $|P|\leq3$~MHz shifts the maxima by up to 3.8~mT. In each of these separate tests the required fraction changes by less than 9\% when we recenter the scan on the lowest-field group.

For the trial Hamiltonian of Sec.~S3, we take $\Bz$ along [100] in a (001) diamond. For the third of the centers with twofold axis along $\pm[100]$, the transverse axes lie along $[011]$ and $[0\bar{1}1]$, at $45^\circ$ to the surface normal. We average the complex responses of the two orientations with equal weights and use the larger $R$ to set the power. At 2.8991~GHz we sample the window in Fig.~6(d) at 81 fields from 16.525 to 20.125~mT (center 18.325~mT). The nonuniformity factor of the dominant transition is 4.7. For an actual experiment, we would repeat the signal calculation with the measured quality factor in field, the available drive power and any resolved or partly resolved hyperfine structure.

\paragraph{Hyperfine and quadrupole interactions of \iso{229}{Th}.} For the \iso{229}{Th} reference spectra in Fig.~5(a) and Table~\ref{tab:examples}, we average six equally weighted Lorentzian lines of width $W=35$~MHz with a spacing $A$ and set the power as for a single line. To assess the effect of nuclear quadrupole coupling, we keep the same power and scan (81 points over $\pm340$~MHz). In the high-field approximation for the electron spin ($S=1/2$) and for an isotropic hyperfine constant $A$, we diagonalize the nuclear Hamiltonian in each of the two electron spin states,
\[
 \frac{H_\pm}{h}=\left(\pm\frac{A}{2}-\frac{\mu\Bz}{hI}\right)I_{\parallel}
 +\frac{\nu_Q}{4I(2I-1)}
 \left[3I_z^2-I(I+1)+\eta_Q(I_x^2-I_y^2)\right].
\]
Here $I=5/2$, $I_{\parallel}$ is the projection along the static field, and $x,y,z$ denote the principal axes of the electric field gradient. We use $\Bz=0.18$~T and $\mu=0.36\,\mu_N$ for the nuclear Zeeman term. For illustration we take $\nu_Q=eQV_{zz}/h=820.32$~MHz and asymmetry parameter $\eta_Q=0.59163$ from the 150~K data for Th$^{4+}$ in CaF$_2$ \cite{Higgins2025}. These parameters give separations of 163 and 232~MHz between the three nuclear doublets in the absence of the Zeeman and magnetic hyperfine interactions.
For equal nuclear populations within each manifold, the transition at offset $(E_i^+-E_j^-)/h$ from the electron Zeeman frequency has weight $|\langle i,+\mid j,-\rangle|^2/6$, where the overlap is between the nuclear eigenvectors of $H_+$ and $H_-$. The weights sum to unity. Up to 36 transitions can contribute, although many overlap. For an axial gradient parallel to the field, the nuclear eigenstates are common to both manifolds and the quadrupole shifts cancel.

For each of 400 isotropically sampled field directions we summed the complex responses of all transitions and applied the same background subtraction as for the sextet. For a known pattern, the ratio of the required number of centers to that for the sextet ranged from 0.63 to 1.23 for $A=82$~MHz and from 0.76 to 0.98 for $A=20$~MHz. With $\nu_Q$ multiplied by 0.5, 1, 2 or 4 and $\eta_Q=0$ or 0.59163, the corresponding ranges over 300 directions per case were 0.43--1.44 and 0.74--1.00. These ranges refer to individual orientations. When several orientations contribute to the spectrum, we first sum their responses with the corresponding population weights. For example, for equal contributions from the three principal directions at the measured gradient and $A=82$~MHz, the ratio is 1.14.

\paragraph{Comparison with measured sensitivities.} For the 200~\textmu m planar microresonator of Ref.~\cite{Narkowicz2005} (13.59~GHz, $Q=37$, $P=16$~\textmu W, conversion factor of 2.9~mT/$\sqrt{\mathrm{W}}$, linewidth of 1.9~G), the measured sensitivity is $4.3\times10^{9}$~spins/$\sqrt{\mathrm{Hz}}$, i.e. the value of $2.3\times10^{9}$~spins/(G\,$\sqrt{\mathrm{Hz}}$) quoted in the Introduction multiplied by the linewidth. For the comparison we take two estimates of the linewidth, 5.3~MHz from the 1.9~G quoted for DPPH, treated here as the absorption FWHM, and 8.0~MHz from the 40~ns free-induction decay measured in the same work, assuming an exponential decay ($W=1/(\pi T_2)$). We assume a critically coupled reflection resonator and a rectangular integration time of 0.5~s, corresponding to a noise bandwidth of 1~Hz. With the measured conversion factor and power, a unit signal-to-noise, single-peak comparison in this bandwidth gives $(0.4$--$1.3)\times10^{9}$~spins/$\sqrt{\mathrm{Hz}}$ for $\Tsys$ between 300 and 1200~K, i.e. 3 to 10 times fewer spins than measured. The same comparison for the 500~\textmu m device of that work (13.55~GHz, $Q=50$, $P=33$~\textmu W, conversion factor of 1.8~mT/$\sqrt{\mathrm{W}}$, measured sensitivity of $3.2\times10^{10}$~spins/$\sqrt{\mathrm{Hz}}$) gives a factor of 14 to 42. The measurement used field modulation and lock-in detection, so that this comparison is approximate.

\section{Decay during implantation and measurement}
\label{app:decay}

For an isotope with decay constant $\lambda$ implanted at a constant rate during a time $t_i$, the fraction remaining after a further waiting time $t_w$ is
\begin{equation}
F=\frac{1-e^{-\lambda t_i}}{\lambda t_i}\,e^{-\lambda t_w},
\label{eq:frac}
\end{equation}
which gives 0.95 for \iso{121}{Sn} and 0.65 for \iso{209}{Pb} for $t_i=1$~h and $t_w=1.5$~h, the shortest delay of route (b) in Sec.~3 (feeding by precursors is neglected). For a delay of 2~h, the fraction remaining for \iso{209}{Pb} decreases to 0.59, increasing the required fractions of Table~\ref{tab:examples} by 11\%. If the population decays during a scan of duration $t$ and the field points are sampled in a balanced order, with white noise and a known decay law, the expected signal-to-noise ratio is that of a static population reduced by the factor
\begin{equation}
\left[\frac{1-e^{-2\lambda t}}{2\lambda t}\right]^{1/2},
\label{eq:decayscan}
\end{equation}
i.e. 0.987 for \iso{121}{Sn} and 0.902 for \iso{209}{Pb} for $t=1$~h. A long sequential sweep would instead require the time at which each field point is measured.

For the 1~mm diameter spot considered at 300~K, a fluence of $10^{13}$~cm$^{-2}$ in 1~h requires $2.2\times10^7$ ions/s. In the EC experiment of Wahl et al.~\cite{Wahl2020}, the average beam current was 3~pA for a spot of 1~mm diameter and the estimated \iso{121}{Sn} to \iso{121m}{Sn} ratio was 44:56. If we assume the same ratio for the 2~mm diameter spot considered at 4.5~K and a total Sn fluence of $10^{13}$~cm$^{-2}$, the fraction of the implanted \iso{121}{Sn} required to detect the lowest-field hyperfine group would increase from 1.1\% to 2.5\% ($5\sigma$, Table~\ref{tab:examples}).

For the mass-231 example of Fig.~5(b), the populations were obtained by integrating the chain \iso{231}{Ra} (103.9~s) $\rightarrow$ \iso{231}{Ac} (7.5~min) $\rightarrow$ \iso{231}{Th} (25.52~h) $\rightarrow$ \iso{231}{Pa} \cite{Nubase26}, for a beam of pure \iso{231}{Ra} implanted at a constant rate during 1~h. For an experimental decay curve the initial populations and feeding rates would be determined from the measured beam composition.

\section{Trial spin Hamiltonian for Pa in diamond}
\label{app:pa}

For Fig.~6(d) we calculated a trial spectrum of \iso{231}{PaV}$_2^-$ for $S=1$ and $I=3/2$. With dimensionless spin operators, the Hamiltonian in frequency units is
\begin{equation}
\frac{H}{h}=\mathbf{S}\cdot\mathbf{D}\cdot\mathbf{S}+\mathbf{S}\cdot\mathbf{A}\cdot\mathbf{I}+\mathbf{I}\cdot\mathbf{P}\cdot\mathbf{I}+\frac{g_e\mu_B}{h}\mathbf{B}_0\cdot\mathbf{S}-\frac{g_n\mu_N}{h}\mathbf{B}_0\cdot\mathbf{I},
\end{equation}
where $g_e=2$ and $g_n=\mu/(I\mu_N)$. We assume that $\mathbf{D}$, $\mathbf{A}$ and $\mathbf{P}$ are diagonal in the same frame, with their principal values given below in the same order ($x,y,z$). Morris et al.~\cite{Morris2024} used PBE for the zero-field splitting tensor and HSE06 for the hyperfine tensor and electric field gradient. They give the principal values $(-713,-898,1611)$~MHz of $\mathbf{D}$ without assigning the axes. We take $D_z=1611$~MHz along the twofold axis and scale the calculated \iso{229}{Pa} hyperfine tensor, $(62.8,1.45,75.9)$~MHz, to \iso{231}{Pa} as described below. The calculated field gradient and the estimated \iso{231}{Pa} quadrupole moment of $-1.72(5)$~b \cite{ENSDF231} give $(-520,-83,603)$~MHz for the principal values of $\mathbf{P}$. For the nuclear Zeeman term we use $\mu=1.99~\mu_N$.
The scaling factor of $5/3$ assumed in Sec.~5 gives $(104.7,2.4,126.5)$~MHz for the principal values of the \iso{231}{Pa} hyperfine tensor. Using the evaluated magnetic moment of \iso{231}{Pa}, 1.99(2)~$\mu_N$ \cite{ENSDF231}, and the shell-model estimate of 1.96~$\mu_N$ for \iso{229}{Pa} \cite{FlambaumMansour2022} gives a factor of 1.69, assuming the calculated tensor for \iso{229}{Pa} refers to the latter moment. This change shifts the maxima of Fig.~6(d) by at most 0.11~mT (0.013~mT for the maximum at 18.3~mT).

The positions of the lines in Fig.~6(d) are uncertain even for the assumed defect structure. The authors of Ref.~\cite{Morris2024} note that their method tends to underestimate the zero-field splitting, and the splitting of the two upper zero-field levels obtained from the tabulated tensor ($|D_x-D_y|=185$~MHz) differs from that in their level diagram (about 330~MHz). The hyperfine tensor has yet to be calculated for \iso{231}{Pa}, and multiplying the trial tensor by 0.5 or 1.5 moves the lowest of the six maxima from 9.9~mT to 13.4 or 6.3~mT [Fig.~6(d)], much more than the shift of about 0.1~mT between the two isotope scalings. If either of the other principal axes coincides with the twofold axis, the resonances of centers with their twofold axis parallel or antiparallel to $\Bz$ lie between about 20 and 50~mT. With the original assignment, a 20\% larger zero-field splitting leaves only two maxima below 40~mT.

\section{Resonator designs, microwave fields and detection thresholds}

The flip-chip reader [Fig.~3(a)] consists of an interdigitated capacitor and a meander inductor with four parallel legs (10~\textmu m wide, at a pitch of 100~\textmu m). This lumped-element resonator is side-coupled to a coplanar feedline on a $7\times6$~mm$^2$ Si chip, so that its resonance appears as a dip in the transmission $S_{21}$ of the feedline. The sample rests on three supports, which define the gap between the implanted face and the superconducting film. For CaF$_2$ at a gap of 5~\textmu m, the coupling to the feedline ($Q_c=515$) limits $Q_L$ to 368 in the ideal-conductor model. We chose this relatively low $Q_L$ to obtain a bandwidth (14~MHz) comparable to the expected EPR linewidths. The static field $\Bz$ is applied in the plane of the chip, along the legs of the meander, and the transverse microwave field $\Bperp$ is concentrated above the legs [Fig.~3(b)], where it reaches 720--740~\textmu T for a stored energy of 1~pJ, compared to about 160~\textmu T midway between the two inner legs and about 50~\textmu T at 150~\textmu m beyond an outer leg. Increasing the gap from 5 to 10~\textmu m reduces the field above the legs by about 40\% [Fig.~3(c)] and the integral of $\Bperp^2$ over the implanted area by 46\% (at equal stored energy), whereas the field becomes more uniform ($\kappa$ decreases from 4.5 to 3.8). At fixed frequency and quality factors, the incident power can then be increased by 4.3~dB for the same signal-weighted mean saturation parameter (Sec.~3.3). With this increase in power, a gap of 10~\textmu m raises the minimum number of detectable spins by only about 13\%. For quantitative comparisons between samples the gap must nevertheless be reproduced, since it changes the signal at a given power.

For the ideal-conductor reference on diamond (5~\textmu m gap, $Q_c=717$), a larger capacitor brings the resonance to 2.899~GHz (Table~\ref{tab:readers}). The field at which the superconducting film has to operate is about 18~mT for the trial Pa-related center, about 0.18~T for a $g=2$ line at 5.04~GHz in fluorides, and 0.23 and 0.74~T for the upper pairs of SnV$^0$ and PbV$^0$, respectively. Superconducting thin-film resonators have shown high quality factors in in-plane fields above 100~mT in specific designs \cite{deGraaf2012,Kroll2019}. The available data for NbTiN show a strong dependence on film thickness and layout. In the thickness series of Ref.~\cite{Kroll2019}, the resonances of devices made from films of 100 and 300~nm could no longer be resolved above about 125~mT, whereas patterned films of 22~nm and nanowires made from a film of about 8~nm \cite{Samkharadze2016} still had internal quality factors $Q_i$ of the order of $10^5$ in in-plane fields of several tesla at temperatures well below 1~K. Closer to the conditions considered here, M{\"u}ller et al.~\cite{Mueller2022} obtained $Q_i>10^5$ for a 4.67~GHz lumped-element resonator patterned in a 150~nm NbTiN film. The internal quality factor remained above this value up to 4.8~K in a temperature sweep and up to 0.18~T in a separate in-plane field sweep. The value of $Q_i$ at 4.5~K in the fields required for SnV$^0$ and PbV$^0$ remains to be determined.

The use of a thin film to operate at high fields also affects the coupling to the implanted spins, since the kinetic inductance can be large in these films, e.g. about 10~pH per square for a 20~nm NbTiN film \cite{Szypryt2024} and an estimated 35~pH per square in Ref.~\cite{Samkharadze2016}, compared to 1~pH per square used to model a 100~nm film \cite{Endo2022}. Increasing the kinetic inductance lowers the resonance frequency and reduces the fraction of the inductive energy stored in the magnetic field at the spins. The film thickness is thus a compromise between field resilience, kinetic inductance and coupling, which we leave open: films of 20--25~nm are candidates, and their sheet inductance, coupling and loss in field remain to be measured.
To illustrate the effect of the kinetic inductance on the design, we repeated the calculation for diamond with the film described as a purely reactive sheet of 1~pH per square. With the layout unchanged, the resonance shifts down by 231~MHz, and reducing the overlap of the capacitor fingers from 146 to 124~\textmu m brings it back to 2.876~GHz, with $Q_L=554$, $Q_c=723$ and a coupling integral 12\% lower than for ideal conductors (Table~\ref{tab:readers}). We refer to this design as the retuned NbTiN sheet. For a thinner film with a higher sheet inductance the reduction in coupling could be appreciably larger, even after retuning the capacitor. Since none of these calculations includes dissipation in the film or its dependence on the field, we would measure the mounted readers at 4.5~K as a function of in-plane field, alignment and power, near 0.23 and 0.74~T for diamond, near 0.18 and 0.25~T for the flip-chip Nb reader on CaF$_2$ ($g=2$ and $|g|=10/7$, Secs.~4 and~S6) and near 0.13--0.15~T for the on-line Nb resonators described below ($g=2$). For Th-related centers, we would first measure the angular dependence of the EPR spectrum on samples prepared under the same conditions and then characterize the response and noise of the mounted reader over the corresponding field range.

The on-line Nb design [Fig.~2(c) and 3(d)] consists of six resonators of the same type, coupled to a U-shaped feedline on a $5.2\times3.6$~mm$^2$ Si chip, which is covered by a 50~nm thick epitaxial fluoride film (the host, CaF$_2$ in the model) and by a 100~nm thick Nb film. The Nb is removed around each resonator, so that the fluoride is exposed to the beam next to the legs of the meander. For a beam of 1~mm diameter centered on the chip, 44\% of the beam area (0.35~mm$^2$) is exposed fluoride, divided between the windows of two neighboring resonators (0.17 and 0.18~mm$^2$). A full-wave model of a single resonator of this design gives a resonance at about 4.2~GHz with $Q_L\approx1.5\times10^{3}$ (the calculated frequency still changed by 3\% in the last mesh refinement), and a circuit model of the complete chip gives six resonances about 135~MHz apart, between 3.6 and 4.3~GHz. Since the two models differ by about 10\% in the frequency of the same resonator, we use them only to estimate the frequency range and spacing of the resonances. For the field normalization we obtained the stored energy from the port response of the full-wave model (see below), which gives $Q_c=1.78\times10^{3}$ and an internal quality factor of $8.6\times10^{3}$ (for the assumed low-loss Nb sheet). Over the window of the resonator itself (0.17~mm$^2$), the coupling integral is $K=0.034$~T$^2$\,m$^2$\,J$^{-1}$. The field of this resonator is negligible in the neighboring window, which is read by the second resonator.

The room-temperature design [Fig.~3(e)] is a loop-gap resonator, i.e. a gold strip (2~\textmu m thick) forming a loop around a square opening of 300~\textmu m and closed by four interdigitated fingers, on a LaAlO$_3$ substrate. For the on-line geometry we take the LaAlO$_3$ substrate itself as a reference host, since the dielectric loading and hence the resonance frequency depend on the material to be implanted. For a strip width of 80~\textmu m, the mode frequency is 14.44~GHz and the intrinsic quality factor is 67, and for a beam of 1~mm diameter, 0.66~mm$^2$ of host is exposed, inside and around the loop. In the flip-chip version (strip width of 40~\textmu m), a diamond sample is mounted at a gap of 10~\textmu m, which gives 15.13~GHz and an intrinsic quality factor of 50. These quality factors are low compared to those of the superconducting resonators, as expected for a normal metal at room temperature, and comparable to that of the microresonator of Ref.~\cite{Narkowicz2005} ($Q=37$ at 13.6~GHz). Since the Au resonators were modeled without a feedline, we assume critical coupling in the sensitivity estimates, i.e. a loaded quality factor equal to half of the intrinsic one.

\begin{table}[!htbp]
\centering
\caption{Parameters of the modeled resonators and estimated minimum number of spins $\Nmin$ detected in 1~h of elapsed time with expected signal-to-noise ratios of 2 and 5, for a single Lorentzian transition of a spin-1/2 benchmark (Sec.~3.3 and Sec.~S1). The letters refer to the measurement routes of Sec.~3; the readers of routes (b) and (d) are flip-chip readers. $A$ is the implanted area that is sensed, $K$ is the coupling integral defined in the text and $\kappa$ accounts for the nonuniformity of the microwave field in setting the power. The flip-chip readers for diamond and CaF$_2$ have a gap of 5~\textmu m and the Au flip-chip reader a gap of 10~\textmu m. ``NbTiN sheet'' is the retuned layout with a reactive sheet of 1~pH per square (no film loss). The reference conditions for $\Nmin$ are a linewidth of 5~MHz (diamond at 4.5~K), 30~MHz (fluoride) or 10~MHz (Au readers), $T_1T_2=10^{-9}$~s$^2$ at 4.5~K or $10^{-12}$~s$^2$ at 300~K, and a system noise temperature of 10~K (cold) or 600~K (room temperature). For the Au readers, $Q_L$ assumes critical coupling to a feedline (half of the intrinsic quality factor). For the on-line Nb design, $A$ is the exposed fluoride in the window of one resonator, within a beam of 1~mm diameter, and the frequency and quality factor are those of the full-wave model of a single resonator.}
\label{tab:readers}
\footnotesize
\setlength{\tabcolsep}{3.8pt}
\begin{tabular}{@{}lllllllll@{}}
\toprule
\multirow{2}{*}{Resonator, sample (route)} & \multirow{2}{*}{$f_0$ (GHz)} & \multirow{2}{*}{$Q_L$} & \multirow{2}{*}{$T$ (K)} & \multirow{2}{*}{$A$ (mm$^2$)} & \multirow{2}{*}{$K$ (T$^2$m$^2$/J)} & \multirow{2}{*}{$\kappa$} & \multicolumn{2}{c}{$\Nmin$ (1 h)} \\
\cmidrule(l){8-9}
 & & & & & & & 2$\sigma$ & 5$\sigma$ \\
\midrule
Diamond, ideal conductor (b) & 2.899 & 536 & 4.5 & 3.14 & 0.049 & 4.6 & $3.5\times10^{8}$ & $8.8\times10^{8}$ \\
Diamond, NbTiN sheet (b) & 2.876 & 554 & 4.5 & 3.14 & 0.043 & 4.8 & $3.8\times10^{8}$ & $9.4\times10^{8}$ \\
Nb, CaF$_2$ (b) & 5.040 & 368 & 4.5 & 3.14 & 0.050 & 4.5 & $1.1\times10^{9}$ & $2.8\times10^{9}$ \\
Nb on-line, fluoride film (c) & 4.21 & $1.5\times10^{3}$ & 4.5 & 0.17 & 0.034 & 3.3 & $1.4\times10^{8}$ & $3.5\times10^{8}$ \\
Au on-line, LaAlO$_3$ (a) & 14.44 & 33 & 300 & 0.66 & 0.027 & 3.6 & $2.5\times10^{9}$ & $6.1\times10^{9}$ \\
Au, diamond (d) & 15.13 & 25 & 300 & 0.79 & 0.019 & 2.7 & $2.5\times10^{9}$ & $6.3\times10^{9}$ \\
\bottomrule
\end{tabular}
\end{table}

\paragraph{Temperature and detection mode.} The signal is proportional to the thermal polarization of the spins, $p=\tanh(hf_0/2k_BT)$ for a spin-1/2 transition, which amounts to 0.12\% at 14.4~GHz and 300~K, and to 1.5\% and 2.7\% at 4.5~K for 2.9 and 5.0~GHz, respectively. In addition, cryogenic HEMT amplifiers reach noise temperatures of a few K \cite{Schleeh2012}, compared to several hundred K for a room-temperature receiver. We assume a receiver covering the resonance frequency of each design, including a separate low-frequency band for the reader on diamond near 2.9~GHz, and take 10~K as the system noise temperature referred to the input of the cold measurement chain. The higher polarization and the lower noise favor the cold readers for weak lines, whereas with the Au readers we can follow changes in the defect and charge-state populations at the implantation temperature.
The benefit of cooling also depends on spin relaxation, since in continuous-wave (CW) detection without saturation the microwave power must be kept below a level that is inversely proportional to $T_1T_2$. The minimum number of detectable spins therefore scales as $(T_1T_2)^{1/2}$ (Sec.~3.3). For centers with $T_1$ of the order of ms or shorter at 4.5~K (as might be the case for centers with strong spin-orbit coupling, Sec.~2), unsaturated CW detection is appropriate. For slowly relaxing centers, such as SiV$^0$ at low temperature, we would first measure the power and temperature dependence and then choose between CW detection at a higher temperature, at which the relaxation is thermally activated, rapid-passage detection \cite{Portis1955,Weger1960} and pulsed (echo) detection \cite{Malissa2013,Sigillito2014,Bienfait2016,Probst2017}. Since rapid passage and echo detection each require a separate treatment, we use unsaturated CW detection as the common basis for comparing the readers.

\paragraph{Spin-1/2 benchmark.} The reference conditions are given in Table~\ref{tab:readers}. We assume a larger linewidth for fluorides because of the unresolved superhyperfine interaction with \iso{19}{F}. For the cold readers, $T_1T_2=10^{-9}$~s$^2$ corresponds, for example, to $T_1=1$~ms and $T_2=1$~\textmu s. Here $T_2$ refers to an individual spin packet, whereas $W$ includes inhomogeneous broadening. A homogeneous linewidth of 5~MHz would correspond to $T_2=1/(\pi W)=64$~ns.
Under the reference conditions of Table~\ref{tab:readers}, the diamond flip-chip reader with ideal conductors would require $3.5\times10^{8}$ (2$\sigma$) to $8.8\times10^{8}$ (5$\sigma$) spins in one hour, i.e. 0.11--0.28\% of the $3.1\times10^{11}$ atoms implanted in a spot of 2~mm diameter at $10^{13}$~cm$^{-2}$, compared to 0.12--0.30\% with the retuned NbTiN sheet and 0.35--0.88\% for the reader on CaF$_2$. The higher quality factor and more concentrated field of the on-line Nb resonator lower the threshold to $1.4\times10^{8}$--$3.5\times10^{8}$ spins, but since the resonator senses a smaller area, the required fraction, 0.8--2.1\% of the $1.7\times10^{10}$ atoms implanted in its window, is about 2.3 times higher than for the flip-chip reader on fluoride. For an internal quality factor of $2\times10^{3}$ instead of the modeled $8.6\times10^{3}$, it would increase by a further factor of 1.6. At room temperature, the Au readers would require $2.5\times10^{9}$ to about $6\times10^{9}$ spins, i.e. 3.7--9.3\% of the $6.6\times10^{10}$ atoms implanted in the exposed host (on-line) and 3.2--8.1\% of the $7.9\times10^{10}$ atoms in a spot of 1~mm diameter (flip-chip on diamond). 
Table~\ref{tab:examples} gives the corresponding thresholds for individual transitions and groups of lines in diamond and fluorides.

\paragraph{Models and uncertainties.} The superconducting flip-chip readers were modeled on a 0.5~mm thick Si chip, with the sample (0.5~mm thick, with relative permittivities of 6.5 for CaF$_2$ at cryogenic temperatures~\cite{Hartnett2004} and 5.68 for diamond) on 5~\textmu m high supports, two ports on the feedline and absorbing boundaries, and with the spin layer at assumed depths of 16~nm (CaF$_2$) and 50~nm (diamond) below the sample surface. The conductors are ideal, except for the NbTiN sheet, which is described by a sheet inductance of 1~pH per square without dissipation. The losses of the superconductor and their dependence on the applied field are omitted from these simulations. To estimate the effect of an additional film loss we use $1/Q_L=1/Q_{L,0}+1/Q_\mathrm{film}$ ($Q_{L,0}$ for the lossless model), at fixed $Q_c$, frequency and field distribution.
For the reader on diamond, the stored energy of the isolated mode is 7.5\% (ideal conductors) and 15.5\% (NbTiN sheet) lower than the estimate from the feedline response, and normalizing the field with the latter would raise the required numbers of spins by 4\% and by 8--9\%, respectively, which indicates the uncertainty of the absolute values. The final mesh refinement of the ideal-conductor reference changed its frequency by 14~MHz and the favorable thresholds for Sn and Pb by about 1\%, whereas the mesh dependence of the model with the NbTiN sheet was not determined. With the layout unchanged, estimates for 0.5 and 2~pH per square place its resonance near 2.77 and 2.50~GHz, i.e. the sheet inductance of the actual film must be measured before the capacitor is dimensioned.

The on-line Nb resonator was modeled in a closed holder, with the spin layer 20~nm below the surface of the exposed fluoride and the Nb film represented by a sheet with a kinetic inductance of 0.25~pH per square and a surface resistance of 5~\textmu$\Omega$ per square (an assumed low-loss case), and its stored energy was obtained from the reflection residue of the port response, $U/P_1=4Q_L^2/(2\pi f_0Q_{e1})$, divided by the squared current in the meander ($U/I^2=1.18\times10^{-9}$~J\,A$^{-2}$, i.e. an effective inductance of 2.36~nH). The last mesh refinement changed the field integral per unit current by 7\%, $K$ by 1\% and $\kappa$ by 1.4\%.

The Au resonators were modeled separately, as modes of a closed package without feedline, with a thickness of 2~\textmu m and a conductivity of $2\times10^{7}$~S/m, on LaAlO$_3$, and with the spin layer 20~nm below the surface of the exposed host (on-line) or of a diamond sample at a gap of 10~\textmu m (flip-chip, with relative permittivities of 24 for LaAlO$_3$ and 5.68 for diamond, and a loss tangent of $2\times10^{-5}$ for both materials). For the Au flip-chip reader, the last mesh refinement changed the frequency by 2\%, the intrinsic quality factor by 7\%, $K$ by less than 1\% and the required fractions of Table~\ref{tab:examples} by about 6\%. The change in frequency alone moves the calculated field of the lower pair by 15~mT, so that search fields must be set from the measured frequency. For the on-line Au design, $K$ changed by 1\% and $\kappa$ was taken from the field shape of a coarser calculation of the same layout (sampling range of 2.3--3.6).

\begin{table}[!htb]
\centering
\caption{Fraction of the implanted atoms (in \%) that must form the center for one targeted scan of 1~h (3519~s of total integration time) to reach an expected signal-to-noise ratio of 2 or 5 for the specified transition or window, at a fluence of $10^{13}$~cm$^{-2}$, for the reference noise and for ten times the reference noise (above 100\%, the required number exceeds the number of implanted atoms). Group-IV centers: transverse geometry of Sec.~2.3, two perpendicular axis families containing half of the centers, implantation of 1~h, decay before and during the scan included. For \iso{121}{Sn}, the fluence and the required fractions refer to the nuclear ground state. We assume a single unsplit line except for the row at 0.222~T, which refers to the lowest-field hyperfine group of \iso{121}{SnV}$^0$ [Fig.~4(b)]. At 4.5~K ($\Tsys=10$~K) we assume a flip-chip reader for diamond with ideal conductors or with the retuned NbTiN sheet (no film loss), a spot of 2~mm diameter and a delay of 1.5~h. At 300~K ($\Tsys=600$~K) we assume an Au flip-chip reader, a spot of 1~mm diameter and a delay of 1~h, with each pair in a separate scan. \iso{229}{Th}: equal-weight sextet with hyperfine spacing $A$ and $g=2$ at 4.5~K [Fig.~5(a)]. \iso{231}{PaV}$_2^-$: window of 3.6~mT centered at 18.3~mT in the trial spectrum of Fig.~6(d) at 4.5~K, with one third of the centers in the selected axis family. All values depend on the assumed linewidth $W$ and relaxation times.}
\label{tab:examples}
\footnotesize
\setlength{\tabcolsep}{3.2pt}
\begin{tabular}{@{}lllll@{\hspace{10pt}}ll@{\hspace{10pt}}ll@{}}
\toprule
\multirow{2}{*}{Center, transition} & \multirow{2}{*}{Reader} & \multirow{2}{*}{$\Bz$ (T)} & \multirow{2}{*}{\shortstack[l]{$W$\\(MHz)}} & \multirow{2}{*}{\shortstack[l]{$T_1T_2$\\(s$^2$)}} & \multicolumn{2}{c}{Reference noise} & \multicolumn{2}{c}{$10\times$ noise} \\
\cmidrule(lr){6-7}\cmidrule(l){8-9}
 & & & & & 2$\sigma$ & 5$\sigma$ & 2$\sigma$ & 5$\sigma$ \\
\midrule
\iso{121}{SnV}$^0$, upper pair & Diamond, ideal conductor & 0.230 & 5 & $10^{-10}$ & 0.10 & 0.25 & 1.0 & 2.5 \\
 &  &  & 15 & $5\times10^{-9}$ & 2.1 & 5.3 & 21 & 53 \\
\iso{121}{SnV}$^0$, lowest-field group & Diamond, ideal conductor & 0.222 & 5 & $10^{-10}$ & 0.43 & 1.1 & 4.3 & 11 \\
\iso{209}{PbV}$^0$, upper pair & Diamond, ideal conductor & 0.741 & 5 & $10^{-10}$ & 0.39 & 0.98 & 3.9 & 9.8 \\
 &  &  & 20 & $5\times10^{-9}$ & 11 & 28 & $>100$ & $>100$ \\
\midrule
\iso{121}{SnV}$^0$, upper pair & Diamond, NbTiN sheet & 0.229 & 5 & $10^{-10}$ & 0.11 & 0.27 & 1.1 & 2.7 \\
\iso{209}{PbV}$^0$, upper pair & Diamond, NbTiN sheet & 0.738 & 5 & $10^{-10}$ & 0.42 & 1.1 & 4.2 & 11 \\
\midrule
\iso{229}{Th} sextet, $A=82$~MHz & Nb, CaF$_2$ & $\sim$0.18 & 35 & $10^{-10}$ & 0.63 & 1.6 & 6.3 & 16 \\
\iso{229}{Th} sextet, $A=20$~MHz & Nb, CaF$_2$ & $\sim$0.18 & 35 & $10^{-10}$ & 0.26 & 0.66 & 2.6 & 6.6 \\
\midrule
\iso{231}{PaV}$_2^-$, trial window & Diamond, ideal conductor & 0.018 & 15 & $10^{-9}$ & 4.1 & 10 & 41 & $>100$ \\
 &  &  & 5 & $10^{-9}$ & 1.9 & 4.8 & 19 & 48 \\
\midrule
\iso{121}{SnV}$^0$, lower pair & Au, diamond (300 K) & 0.269 & 10 & $10^{-12}$ & 7.7 & 19 & 77 & $>100$ \\
\iso{121}{SnV}$^0$, upper pair & Au, diamond (300 K) & 0.716 & 10 & $10^{-12}$ & 7.9 & 20 & 79 & $>100$ \\
\bottomrule
\end{tabular}
\end{table}

\section{\texorpdfstring{Spin transitions and sensitivity estimates for SnV$^0$ and PbV$^0$}{Spin transitions and sensitivity estimates for SnV0 and PbV0}}

\paragraph{Transverse field.} For a static field perpendicular to the defect axis $z$, the axial triplet Hamiltonian is $H/h=DS_z^2+\gamma_f\Bz S_x$, neglecting hyperfine, strain and rhombic terms, with $D>0$ and $\gamma_f=g\mu_B/h\approx28.0$~GHz/T for $g=2$. In frequency units, the three levels are $-\nu$, $D$ and $D+\nu$, with $\nu=[(D^2+4\gamma_f^2\Bz^2)^{1/2}-D]/2$, so that the two upper levels are separated by $\nu$ (the upper pair) and the two lower levels by $D+\nu$ (the lower pair). For a reader of frequency $f$, the corresponding resonance fields are
\begin{equation}
B_\mathrm{up}=\frac{[f(f+D)]^{1/2}}{\gamma_f}, \qquad B_\mathrm{low}=\frac{[f(f-D)]^{1/2}}{\gamma_f}\quad (f\geq D),
\label{eq:pairs}
\end{equation}
where the lower pair is resonant at a nonzero field only for $f>D$ (at zero field for $f=D$). A microwave field along the defect axis drives the upper pair with a squared spin matrix element $(D+\nu)/(D+2\nu)$ and the lower pair with $\nu/(D+2\nu)$. The two values are interchanged for a microwave field perpendicular to both $\Bz$ and the defect axis, so that both transitions are allowed for the mixed polarization of a planar resonator.

\begin{figure}[!htbp]
\centering
\includegraphics[width=0.94\textwidth]{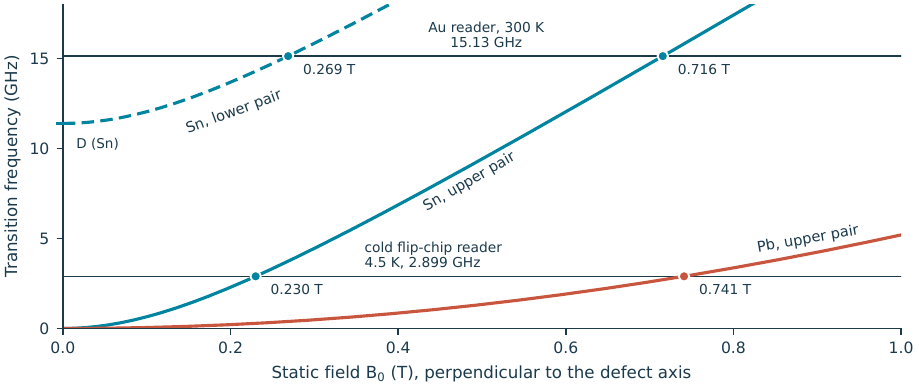}
\caption{Transition frequencies of SnV$^0$ and PbV$^0$ in diamond for a static field perpendicular to the defect axis. We take $g=2$ and the calculated zero-field splittings $D$ of 11.393~GHz for SnV$^0$ and 145.520~GHz for PbV$^0$ \cite{Gali2023}. The solid curves give the frequencies of the upper pairs and the dashed curve that of the lower pair of SnV$^0$. The horizontal lines indicate the frequencies of the flip-chip readers for diamond at 4.5~K (2.899~GHz, ideal-conductor reference) and 300~K (15.13~GHz, Au), and the symbols mark the corresponding resonance fields in the absence of hyperfine splitting. For the retuned NbTiN sheet (2.876~GHz), the upper pairs are resonant at 0.229 and 0.738~T.}
\label{fig:triplets}
\end{figure}

For the 2.899~GHz reader for diamond (Sec.~3.2), only the upper pair is accessible, at 0.230~T for SnV$^0$ and 0.741~T for PbV$^0$ [Fig.~\ref{fig:triplets}], with squared matrix elements of 0.83 and 0.98, respectively, for a microwave field along the defect axis. The population differences at 4.5~K are 0.0097 and 0.0045, respectively. For PbV$^0$, the larger zero-field splitting ($hD/k_B\approx7$~K) leaves fewer spins in the upper pair. For a (001) diamond we orient the in-plane field $\Bz$ along [110], so that two of the four $\langle111\rangle$ axis families are perpendicular to the field and the microwave field of the meander has components both along their axes and perpendicular to them. The other two families lie at $35.3^\circ$ to the field and resonate at 63.6~mT (Sn) and 63.4~mT (Pb), but with squared couplings of only 1.7\% and 0.010\% of those of the perpendicular families. For comparison, with the field along the defect axis, the $m_s=\pm1$ pair reaches 2.899~GHz at 51.8~mT, where its magnetic dipole matrix element vanishes, and the ordinary $m_s=0\leftrightarrow m_s=-1$ transition requires 0.30~T for Sn and 5.1~T for Pb. A transverse field thus gives access to a transition with an appreciable matrix element at a few GHz even for PbV$^0$.

At the resonance fields calculated for 2.899~GHz, a deviation of $1^\circ$ from perpendicularity increases the splitting of the upper pair by 6.3~MHz for SnV$^0$ and 87~MHz for PbV$^0$. The splitting also depends on strain. Adding a term $E(S_x^2-S_y^2)$ to $H/h$, with $\Bz$ along $x$, gives $\partial\nu/\partial E=1.83$ and 1.98, respectively, at $E=0$. A distribution of $E$ over a few MHz could therefore contribute appreciably to the linewidth of 5~MHz assumed in Sec.~3.4.

A reader operating above the zero-field splitting gives access to both pairs. With the room-temperature Au reader on diamond (15.13~GHz, Sec.~3.2), the lower pair of SnV$^0$ is resonant at 0.269~T and the upper pair at 0.716~T [Fig.~\ref{fig:triplets}], whereas the much larger splitting of PbV$^0$ allows access only to the upper pair at 1.76~T. If both lines of SnV$^0$ are observed at the same frequency, their positions give the two parameters of this model, $D=f(B_\mathrm{up}^2-B_\mathrm{low}^2)/(B_\mathrm{up}^2+B_\mathrm{low}^2)$ and $|g_\perp|=(hf/\mu_B)[2/(B_\mathrm{up}^2+B_\mathrm{low}^2)]^{1/2}$. An independent test of the model then requires a further observable, e.g. the angular dependence, a second frequency at the same temperature or an independently known $g$. The lower pair is the more sensitive of the two to $D$: at 15.13~GHz, increasing $D$ by 0.1~GHz from the calculated value shifts the lower pair by $-3.6$~mT and the upper pair by $+1.3$~mT.

\paragraph{Film losses.} For the retuned NbTiN reader, $Q_{L,0}=554$ (Table~\ref{tab:readers}). At fixed coupling to the feedline and field distribution, an additional film loss corresponding to $Q_\mathrm{film}=1000$ therefore increases the required fractions by a factor of $Q_{L,0}/Q_L=1+Q_{L,0}/Q_\mathrm{film}\simeq1.55$ (Sec.~S4), giving the thresholds quoted in Sec.~3.4.

\paragraph{Room-temperature measurements.} Once a line has been identified at 4.5~K, we could follow its linewidth and saturation behavior as a function of temperature over the operating range of the superconducting reader. To establish whether we can detect the line at room temperature we would then use a normal-metal reader. For SnV$^0$ we consider the Au flip-chip reader [route (d)]. Since the room-temperature linewidth and relaxation times are unknown, we take $W=10$~MHz and $T_1T_2=10^{-12}$~s$^2$. For a spot of 1~mm diameter and a delay of 1~h, we consider a separate 1~h scan of each pair. The required fraction of the implanted \iso{121}{Sn} is then 7.7\% (2$\sigma$) to 19\% (5$\sigma$) for the lower pair and 7.9--20\% for the upper pair. Shortening the delay to 0.5~h reduces these values by about 1\%. Most of the roughly 75-fold increase relative to the favorable case at 4.5~K is due to the smaller population difference and higher noise temperature. At ten times the reference noise neither pair would reach $z=5$.
Since the thresholds are similar, we would use the lower pair when the available field is limited. For either pair, reducing the gap from 10 to 5~\textmu m increases $K$ by 40\%, but the concentration of the microwave field near the conductor also reduces the power we can apply without saturating the spins. The calculated fractions decrease by only 2.8\% for the lower pair and 3.4\% for the upper pair, i.e. by less than the change of about 6\% in the last mesh refinement (Sec.~S4). Our calculations therefore do not show which gap is preferable, and we keep 10~\textmu m as the reference.

\paragraph{Higher frequency at 4.5~K.} For SnV$^0$, the lower pair accessible with the room-temperature Au reader suggests a further possibility for measurements at 4.5~K. A cold reader operating at 15~GHz would bring this pair into resonance at 0.263~T for $D=11.393$~GHz and $g=2$, i.e. in the same field range as the upper pair at 2.899~GHz (0.230~T). The population difference would increase from 0.0097 to 0.055, a factor of 5.7 due mainly to the higher frequency. For such a reader, which we have not simulated, the sensitivity would also depend on the component of the microwave field driving the transition, the losses, receiver noise, linewidth and relaxation times. The frequency would have to exceed $D$ by a sufficient margin to ensure a resonance at a nonzero field. If, for illustration, $D$ differed by $\pm15$\% from the calculated value (9.7 to 13.1~GHz), a reader at 13~GHz would miss the lower pair for $D>13$~GHz, whereas at 15~GHz the same uncertainty would place the resonance between 0.19 and 0.32~T.

\section{Hyperfine coupling and detection thresholds in fluorides}

The hyperfine coupling depends on where the unpaired electron is localized and must be determined experimentally. For a crystal-field doublet derived from a $5f^1$ configuration, the unpaired electron is localized mainly on Th, and we take as a reference the hyperfine constant of the free Th$^{3+}$ ion in its $5F_{5/2}$ ground state, 82~MHz \cite{Campbell2011,Zitzer2025}. Projection onto a crystal-field doublet can change the magnitude and anisotropy of the interaction (to about 137~MHz for an isolated, pure cubic $\Gamma_7$ doublet of a $J=5/2$ ion). For this doublet, $|g|=10/7$, so that the resonance at 5.040~GHz would occur at 0.25~T. The smaller gyromagnetic ratio alone would increase the required number of spins by a factor of 1.4 [Eq.~(2)]. Moreover, for $A=137$~MHz the sextet spans 685~MHz, requiring a wider scan than the 680~MHz used in Sec.~S1.
Depending on the crystal field, the ground state of Th$^{3+}$ could also derive from the $6d^1$ configuration, as observed in a molecular Th(III) compound with a $g$ value close to 2 \cite{Kot1988}. The hyperfine constant of the free ion in the $6D_{3/2}$ state is 155~MHz \cite{Campbell2011}. At a Th site without inversion symmetry, the ground state may have both $5f$ and $6d$ character.

An electron bound to a nearby defect may also occupy a state with appreciable Th character. If most of the spin density is on a neighboring site, however, the hyperfine coupling to Th could be small (e.g. 20~MHz) compared to the linewidth, to which the surrounding \iso{19}{F} nuclei also contribute through the superhyperfine interaction.

\paragraph{Sensitivity.} For the two flip-chip examples of Sec.~4 we take $g=2$, $W=35$~MHz and $T_1T_2=10^{-10}$~s$^2$. Compared to the reference conditions for fluorides in Table~\ref{tab:readers}, we assume a slightly larger linewidth and a tenfold smaller $T_1T_2$ product, allowing a higher microwave power before saturation (see Sec.~S4 for the dependence of the threshold on $T_1T_2$). Both quantities remain to be determined experimentally for the Th-related centers.
For epitaxial CaF$_2$ films, we could also use the on-line Nb resonators described in Secs.~3.2 and~S4 [route (c)]. At the same fluence of $10^{13}$~cm$^{-2}$, the two sextets would require 1.5--3.7\% ($A=82$~MHz) and 0.6--1.5\% ($A=20$~MHz) of the \iso{229}{Th} atoms in the exposed window of one resonator to form the center. This geometry would also allow us to follow the evolution of the centers after implantation without remounting the sample.

\setlength{\bibsep}{7pt plus 1pt minus 1pt}
\bibliographystyle{unsrtnat}
\bibliography{refs}